\documentclass[11pt]{article}
\usepackage[margin=1in]{geometry}
\usepackage{amsmath,amssymb,amsfonts,amsthm,mathtools}
\usepackage{dsfont}
\usepackage{booktabs}
\usepackage{graphicx}
\usepackage{float}
\usepackage{algorithm}
\usepackage{xcolor}
\usepackage{algpseudocode}
\usepackage{enumitem}
\usepackage[round,authoryear]{natbib}
\usepackage[colorlinks=true,citecolor=blue,linkcolor=blue,urlcolor=blue]{hyperref}
\usepackage{microtype}
\usepackage{subcaption}
\usepackage{indentfirst}
\usepackage{authblk}
\newcommand{\simplotdir}{plot}
\newcommand{\E}{\mathbb{E}}
\newcommand{\PP}{\mathbb{P}}

\newcommand{\one}{\mathds{1}}

\newcommand{\indep}{\perp\!\!\!\perp}

\newcommand{\rhohat}{\widehat\rho}
\newcommand{\soft}{s_\delta}
\newcommand{\sigmoid}{\sigma_\delta}
\DeclareMathOperator{\expit}{expit}
\theoremstyle{definition}
\newtheorem{theorem}{Theorem}[section]
\newtheorem{lemma}[theorem]{Lemma}
\newtheorem{proposition}[theorem]{Proposition}

\newtheorem{assumption}[theorem]{Assumption}

\title{Targeted/Double Machine Learning for Bounds on the Conditional Probability of Benefit}
\author[1]{Jiacheng Ge \footnote{Corresponding Author, E-mail: jg7710@nyu.edu}}
\author[1]{Iv\'an D\'iaz}

\affil[1]{Division of Biostatistics, Department of Population Health, 
New York University Grossman School of Medicine, New York, NY, USA}
\date{\today}

\begin{document}
\maketitle

\begin{abstract}
Personalized decision making requires knowing more than whether individuals within particular covariate strata benefit on average. Other features of the individual treatment effect distribution can also be informative, for instance the proportions of individuals who benefit and who are harmed within covariate strata. While these probabilities are not point identified because the individual treatment effect is fundamentally unobservable, partial identification bounds have been recently derived. We leverage recent developments in targeted/double machine learning to propose two cross-fitted estimators for these bounds: a plug-in estimator where the identified components are first estimated and then plugged into the maxima and minima, and a direct estimator that targets smooth approximations to the maxima and minima. We derive error bounds for both strategies and characterize the effect of smoothing. We study their finite-sample behavior in a simulation with latent confounding in the observational arm. In the primary simulation, plug-in estimation attains a smaller integrated mean-squared error at every sample size. We illustrate the use of the estimators in an application to the Women's Health Initiative (WHI) study, where the plug-in estimator produces narrower estimated probability-of-benefit intervals on average than those from the smoothed and trial-only estimators for a harmonized five-year global-index outcome.
\end{abstract}

\section{Introduction}
\label{sec:introduction}
Individual treatment decisions should ideally be based on the treatment effect at the individual level. However, observing all potential outcomes for any individual is not possible, which renders the individual treatment effect (ITE) $Y(1)-Y(0)$  unidentifiable, where we have used $Y(s)$ to denote the counterfactual outcome that would have been observed under treatment level $s$. As a consequence, most methods for personalization focus on summaries of the distribution of the ITE within covariate strata. For instance, much of the literature targets the conditional average treatment effect (CATE), defined as the mean treatment effect within a covariate stratum, $\E\{Y(1)-Y(0)\mid W=w\}$. Many flexible machine-learning methods are available for estimating it \citep{wager2018estimation,kunzel2019metalearners,shalit2017estimating, nie2021quasi}. For binary outcomes, the individual effect is $1$ when treatment changes failure to success, $-1$ when it changes success to failure, and $0$ when the two outcomes agree. This leads to
\[
    \E\{Y(1)-Y(0)\mid W=w\}
    =
    \PP\{Y(1)=1,Y(0)=0\mid W=w\}
    -
    \PP\{Y(1)=0,Y(0)=1\mid W=w\}.
\]
The first probability on the right-hand side is the conditional probability of benefit (treatment turns what would otherwise be a failure into a success), and the second is the conditional probability of harm (treatment turns what would otherwise be a success into a failure). Because the CATE is their difference, it cannot tell the two apart. A CATE of zero can mean that treatment changes no one's outcome, or that it helps and harms equal fractions of individuals. However, those two situations may call for different clinical interpretations and different patient choices, especially when patients do not weigh potential benefits and harms equally.

We illustrate this distinction using Women's Health Initiative (WHI) data \citep{whi1998design} to study the effect of estrogen-plus-progestin (E+P) therapy versus no E+P on five-year freedom from a composite health event (coronary heart disease, invasive breast cancer, stroke, pulmonary embolism, endometrial cancer, colorectal cancer, hip fracture, or death from other causes). In Section~\ref{sec:whi}, we compare two women with estimated CATEs of about $4.4$ percentage points and markedly different benefit and harm intervals. For one woman, the estimated probability of benefit lies between $4.4\%$ and $5.5\%$, and the probability of harm between $0\%$ and $1.1\%$. For the other, the corresponding intervals are $13.4\%$ to $20.9\%$ for benefit and $9.1\%$ to $16.5\%$ for harm. Thus, nearly identical conditional average effects can accompany very different chances of benefit and harm. These differences matter for a decision maker concerned about treatment-induced harm. Table~\ref{tab:whi_profiles} gives the women's clinical characteristics and estimated bounds.

Response-type probabilities such as the probability of benefit are generally not point identifiable \citep{manski2003partial}, and making progress often requires treating them as partially identified targets. Multiple works have proved that adding observational data to a randomized study can tighten bounds on the probabilities of benefit and harm even when treatment choice is confounded \citep{tian2000probabilities,li2023role,kuroki2011statistical,mueller2023personalized}. The observed treatments and outcomes impose additional restrictions on the possible patterns of benefit and harm, ruling out some possibilities that trial data alone cannot exclude. Intuitively, the tighter bounds occur because confounded treatment choices carry information about the potential for improved treatment effectiveness \citep{stensrud2024optimal}.

We take these conditional Tian--Pearl type bounds as the estimation target and develop targeted/double machine-learning estimators and estimation error bounds for them. Estimating partially identified targets like these with flexible machine learning connects to a growing literature on debiased and orthogonal estimation for bounds, including influence-function estimation of the probability of causation \citep{cuellar2020nonparametric}, estimation and inference for intersection (max/min) bounds \citep{chernozhukov2013intersection}, and orthogonal debiased estimation of partial-identification bounds \citep{semenova2025generalized}. Margin-based and smoothed estimation of bounds averaged over covariates are developed by \citet{levis2025covariate,semenova2025intersection}. Here we study the conditional lower and upper bounds and their regression error. Combining a randomized trial with observational data is also the subject of a large data-fusion literature \citep{dahabreh2019generalizing,bareinboim2016causal,rudolph2017robust} that transports or generalizes trial evidence across sources and mostly targets point-identified estimands such as the CATE, whereas here the two sources jointly identify the components of a partially identified bound.

We make three main contributions. First, we propose two cross-fitted estimators for the conditional bounds. Strategy~1 estimates the identified components of the bound and then applies the exact max/min Fr\'echet map, whereas Strategy~2 directly estimates a smooth approximation to the max/min using an orthogonal pseudo-outcome \citep{chernozhukov2018double,kennedy2024semiparametric,foster2023orthogonal}. Second, we derive error bounds for both estimators. Third, we evaluate them in simulations with unobserved confounding in the observational arm and illustrate them in a real-data application.

The rest of the paper is organized as follows. Section~\ref{sec:setup} states the causal assumptions and gives the conditional identification formula. Section~\ref{sec:estimators} defines the two estimators and gives error bounds. Section~\ref{sec:simulations} reports simulation evidence under latent confounding. Section~\ref{sec:whi} applies the estimators to WHI data, and Section~\ref{sec:discussion} provides a discussion.

\section{Setup and Identification}
\label{sec:setup}

We define $O = (W,V,T,Y)$, where $W\in\mathcal W$ are covariates, $V\in\{0,1\}$ indexes the data source, $T\in\{0,1\}$ is treatment, and $Y\in\{0,1\}$ is the outcome. We use $V=0$ for a randomized trial and $V=1$ for the observational population. We use a single symbol $T$ for the treatment indicator in both sources: under $V=0$ it is the randomized assignment, and under $V=1$ it is the individual's real-world treatment choice. Let $Y(s)$ be the potential outcome under treatment $s\in\{0,1\}$. We take $Y=1$ to be favorable. 

Define the conditional probabilities of benefit and harm by $p_B(w)=\PP\{Y(1)>Y(0)\mid W=w\}$ and $p_H(w)=\PP\{Y(1)<Y(0)\mid W=w\}$. For binary outcomes, their difference is the CATE, $\tau(w)=p_B(w)-p_H(w)$.

Consider a measurable treatment rule $d(W)\in\{0,1\}$, and write $Y(d)=d(W)Y(1)+\{1-d(W)\}Y(0)$. Two possible objectives are the mean outcome and the probability that the chosen action gives a better outcome than the alternative,
\[
\begin{aligned}
J(d)&=\E[Y(d)]=\E[Y(0)]+\E[d(W)\tau(W)],\\
G(d)&=\PP\{Y(d)>Y(1-d)\}=\E[p_H(W)]+\E[d(W)\tau(W)].
\end{aligned}
\]
Although there has been some debate on the appropriateness of objectives such as $G(d)$ due to their counterfactual nature \citep{dawid2000causal,sarvet2025perspectives, mueller2025meaning, pearl2000comment, sarvet2025rejoinder}, both objectives depend on $d$ only through $\E[d(W)\tau(W)]$ and therefore have the same maximizers over any common policy class. Among unrestricted rules, treatment is optimal when $\tau(w)>0$. 

However, $G(d)$ gives equal weight to treating an individual who would benefit and withholding treatment from an individual who would be harmed. Decision makers may instead place greater weight on avoiding treatment-induced harm than on achieving benefit, reflecting one interpretation of the medical maxim ``first, do no harm'' \citep{benmichael2024asymmetric,sarvet2025perspectives}. To represent this preference, consider
\[
G_\omega(d)=\E[d(W)p_B(W)+\omega\{1-d(W)\}p_H(W)],\qquad \omega\ge1.
\]
This objective rewards treating someone who benefits and withholding treatment from someone it would harm, with relative weight $\omega$ on the latter. An unrestricted optimal rule is therefore $d_\omega^*(w)=\one\{p_B(w)-\omega p_H(w)>0\}=\one\{\tau(w)-(\omega-1)p_H(w)>0\}$, with either action optimal at equality. This is the zero-treatment-cost case of the asymmetric counterfactual utility rule of \cite{benmichael2024asymmetric}, with their loss-to-gain ratio equal to $\omega$. At $\omega=1$, CATE alone determines the preferred action. At $\omega>1$, the decision also depends on the probability of harm.

While \citet{benmichael2024asymmetric} develop methods for learning minimax decision rules under partially identified asymmetric counterfactual utilities, we focus on estimating bounds on the conditional probabilities of benefit and harm. Reporting these bounds separately and independently of a treatment rule can help patients and clinicians understand the range of benefit and harm probabilities compatible with the data and assumptions, and assess treatment options under different preferences for balancing benefit against harm. For example, in our real-data illustration in Section~\ref{sec:whi}, we study estrogen-plus-progestin (E+P) therapy using Women's Health Initiative data. One patient in Table~\ref{tab:whi_profiles} has an estimated CATE of $4.4$ percentage points, with estimated bounds of $13.4\%$--$20.9\%$ for $p_B(w)$ and $9.1\%$--$16.5\%$ for $p_H(w)$. With equal weights on benefit and harm ($\omega=1$), the rule favors E+P. When avoiding harm receives twice the weight of achieving benefit ($\omega=2$), the rule instead favors no E+P for every harm probability within the estimated interval.

In what follows, we focus on estimating the conditional probability of benefit. The corresponding results for harm follow by swapping the outcome labels.  For covariate values $w$, our estimand is
\begin{equation}
\label{eq:theta_target}
    \theta(w)=p_B(w)=\PP\{Y(1)=1,Y(0)=0\mid W=w\}.
\end{equation}
Partial identification of the probability of benefit is achieved under the following assumptions \citep{tian2000probabilities,kuroki2011statistical}.

\begin{assumption}[Consistency]
\label{ass:consistency}
If $T=s$, then $Y=Y(s)$, for $s\in\{0,1\}$.
\end{assumption}

\begin{assumption}[No unmeasured confounders]
\label{ass:trial_exchangeability}
$T \indep Y(s)\mid (W,V=0)$, for $ s\in\{0,1\}$.
\end{assumption}

\begin{assumption}[Transportability]
\label{ass:transportability} $
(Y(0),Y(1))\indep V\mid W.$
\end{assumption}

\begin{assumption}[Positivity]
\label{ass:positivity}
On the covariate support under study, $
\PP(V=v\mid W=w)>0$ for $v\in\{0,1\}$, 
 and $\PP(T=t\mid V=v,W=w)>0$, for $t\in\{0,1\}$ and $v\in\{0,1\}$.
\end{assumption}

Consistency links the observed outcome to the potential outcome under the treatment received. Trial randomization makes treatment independent of each potential outcome conditional on $W$. Transportability assumes that the joint distribution of $(Y(0),Y(1))$ given $W$ is the same in both sources \citep{bareinboim2016causal,rudolph2017robust,dahabreh2019generalizing}. Positivity ensures that both sources and treatment groups are represented at the covariate values under study.

We define the following functions, which will be used for partial identification. For $s,t\in\{0,1\}$, let
\[
\begin{aligned}
    \rho_s(y,t\mid w) &= \PP\left(Y(s)=y,T=t\mid V=1,W=w\right), \\
    q_s(y\mid w) &= \PP\left(Y(s)=y,T=s\mid V=1,W=w\right), \\
    m_s(y\mid w) &= \PP\left(Y(s)=y\mid V=1,W=w\right), \\
    e_t(w) &= \PP(T=t\mid V=1,W=w).
\end{aligned}
\]
Within the observational population at covariate values $w$, $\rho_s(y,t\mid w)$ is the joint probability of $Y(s)=y$ and receiving treatment $t$, with $q_s(y\mid w)$ denoting the factual case $t=s$. The marginal $m_s(y\mid w)$ gives the probability of $Y(s)=y$ across both actual treatment groups, and $e_t(w)$ gives the probability of receiving treatment $t$. 

\begin{proposition}[Conditional version of Tian--Pearl probability of benefit bounds]
\label{prop:frechet_bounds} Define
\begin{align}
    \theta^L(w)
    &=\sum_{t=0}^1
      \max\{0,\rho_0(0,t\mid w)+\rho_1(1,t\mid w)-e_t(w)\},
    \label{eq:lower_bound}\\
    \theta^U(w)
    &=\sum_{t=0}^1
      \min\{\rho_0(0,t\mid w), \rho_1(1,t\mid w)\}.
    \label{eq:upper_bound}
\end{align}
Then the target in \eqref{eq:theta_target} satisfies
\[
    \theta^L(w)\le\theta(w)\le\theta^U(w).
\]
The bounds are sharp, meaning that, for each $w$, the lower and upper bounds can each be attained by a joint distribution of $(Y(0),Y(1))$ constructed within each treatment stratum and compatible with the identified marginals.
\end{proposition}

We refer to $\theta^L$ and $\theta^U$ as the fused bounds because they combine information from the randomized trial and observational study. The proof, together with the equivalence between these bounds and those given by \cite{tian2000probabilities}, is shown in Appendix~\ref{app:proofs}. For comparison, trial data alone give the bounds $\theta_{\mathrm{tr}}^L(w)=\max\{0,m_0(0\mid w)+m_1(1\mid w)-1\}$ and $\theta_{\mathrm{tr}}^U(w)=\min\{m_0(0\mid w),m_1(1\mid w)\}$. The bounds in Proposition~\ref{prop:frechet_bounds} are contained in this trial-only interval \citep{tian2000probabilities,kuroki2011statistical}. We use the trial-only bounds as a comparator in Section~\ref{sec:whi}.

We next show how the component probabilities in the bounds of Proposition~\ref{prop:frechet_bounds} are identified from the trial and observational data. When $t=s$, we trivially have $\rho_s(y,t\mid w)= q_s(y\mid w)$. When $t\ne s$, since treatment is binary,
\[
\begin{aligned}
    m_s(y\mid w)
    &= \PP\left(Y(s)=y\mid V=1,W=w\right) \\
    &= \PP\left(Y(s)=y,T=s\mid V=1,W=w\right)
       + \PP\left(Y(s)=y,T=t\mid V=1,W=w\right) \\
    &= q_s(y\mid w)+\rho_s(y,t\mid w).
\end{aligned}
\]
Therefore $\rho_s(y,t\mid w)=m_s(y\mid w)-q_s(y\mid w)$.  Taken together the above cases lead to
\begin{equation}
\label{eq:rho_identity}
    \rho_s(y,t\mid w)
    =
    \begin{cases}
    q_s(y\mid w), & t=s,\\
    m_s(y\mid w)-q_s(y\mid w), & t\ne s.
    \end{cases}
\end{equation}
For $t=s$, the factual joint $q_s(y\mid w)$ can be observed in the observational sample because
\[
\begin{aligned}
    q_s(y\mid w)
    &=
    \PP\{Y(s)=y,T=s\mid V=1,W=w\} \\
    &=
    \PP(Y=y,T=s\mid V=1,W=w) && \text{by Assumption~\ref{ass:consistency}}.
\end{aligned}
\]
For $t\ne s$, \eqref{eq:rho_identity} also requires the marginal $m_s(y\mid w)$. In the observational sample, $\PP(Y=y\mid T=s,V=1,W=w)$ need not equal this marginal because treatment choice may be confounded. Trial randomization and transportability instead can give
\begin{equation}
\label{eq:m_identification}
\begin{aligned}
    m_s(y\mid w)
    &= \PP\left(Y(s)=y\mid V=1,W=w\right) \\
    &= \PP\left(Y(s)=y\mid V=0,W=w\right) && \text{by Assumption~\ref{ass:transportability}} \\
    &= \PP\left(Y(s)=y\mid T=s,V=0,W=w\right) && \text{by Assumption~\ref{ass:trial_exchangeability}} \\
    &= \PP\left(Y=y\mid T=s,V=0,W=w\right) && \text{by Assumption~\ref{ass:consistency}}.
\end{aligned}
\end{equation}

\section{Double Machine Learning Estimators}
\label{sec:estimators}
A plug-in estimator first estimates the probabilities in \eqref{eq:lower_bound}--\eqref{eq:upper_bound} and substitutes them into the bound formulas. We use doubly robust learners for $m_s$, $q_s$, and $e_t$ to estimate these probabilities. We call this estimator Strategy 1 (S1). Strategy 2 (S2) smooths the max/min operations and estimates each smoothed bound by regressing its pseudo-outcome on $W$. Both strategies use cross-fitting and follow the targeted/double machine learning framework \citep{rubin2007doubly,chernozhukov2018double,kennedy2024semiparametric,foster2023orthogonal}. Let $I_1,\ldots,I_K$ denote the cross-fitting folds and $D_{-k}=\{O_i:i\notin I_k\}$ the training data for fold $k$. We refer to nuisance estimation on $D_{-k}$ as the first stage and regression of the resulting pseudo-outcomes on $W$ using $I_k$ as the second stage.

\subsection{Strategy 1: Plug-in doubly robust learner}
\label{sec:s1}\label{sec:component_pseudooutcomes}

We estimate the component probabilities by regressing pseudo-outcomes on $W$, then substitute the estimates into the bound formulas. Each pseudo-outcome is doubly robust in the sense that it has the correct conditional mean if either the first-stage component estimate or the corresponding probability estimate is correct.

Define $\pi_v(w)=\PP(V=v\mid W=w)$ for $v\in\{0,1\}$ and $\lambda_s(w)=\PP(T=s\mid V=0,W=w)$ for $s\in\{0,1\}$, where $\lambda_s$ is known by design of the trial. For fold $k$, let $\widetilde m_s(y\mid w)$, $\widetilde q_s(y\mid w)$, $\widetilde e_t(w)$, and $\widetilde\pi_v(w)$ denote preliminary estimates fitted on $D_{-k}$. We construct doubly robust pseudo-outcomes by adding a residual weighted by its inverse selection probability to each component estimate. For $m_s$, the residual comes from trial arm $s$, with selection probability $\pi_0(W)\lambda_s(W)$, giving
\begin{equation}
\label{eq:phi_m}
    \varphi_{m_s(y)}(O)
    =
    \widetilde m_s(y\mid W)
    +
    \frac{\one\{V=0,T=s\}}
    {\lambda_s(W)\,\widetilde\pi_0(W)}
    \{\one(Y=y)-\widetilde m_s(y\mid W)\}.
\end{equation}
For $q_s$ and $e_t$, the residuals come from the observational sample, with selection probability $\pi_1(W)$. Their pseudo-outcomes are
\begin{align}
\label{eq:phi_q}
    \varphi_{q_s(y)}(O)
    &=
    \widetilde q_s(y\mid W)
    +
    \frac{\one\{V=1\}}{\widetilde\pi_1(W)}
    \{\one(Y=y,T=s)-\widetilde q_s(y\mid W)\},\\
\label{eq:phi_e}
    \varphi_{e_t}(O)
    &=
    \widetilde e_t(W)
    +
    \frac{\one\{V=1\}}{\widetilde\pi_1(W)}
    \{\one(T=t)-\widetilde e_t(W)\}.
\end{align}

\begin{proposition}[Conditional means of the component pseudo-outcomes]
\label{prop:component_means}
Conditional on the first-stage training data, the pseudo-outcomes satisfy
\[
\begin{aligned}
\E\{\varphi_{m_s(y)}(O)\mid W=w\}-m_s(y\mid w)
&= \frac{\pi_0(w)-\widetilde\pi_0(w)}{\widetilde\pi_0(w)}
   \{m_s(y\mid w)-\widetilde m_s(y\mid w)\},\\
\E\{\varphi_{q_s(y)}(O)\mid W=w\}-q_s(y\mid w)
&= \frac{\pi_1(w)-\widetilde\pi_1(w)}{\widetilde\pi_1(w)}
   \{q_s(y\mid w)-\widetilde q_s(y\mid w)\},\\
\E\{\varphi_{e_t}(O)\mid W=w\}-e_t(w)
&= \frac{\pi_1(w)-\widetilde\pi_1(w)}{\widetilde\pi_1(w)}
   \{e_t(w)-\widetilde e_t(w)\}.
\end{aligned}
\]\end{proposition}

The proof is given in Appendix~\ref{app:pseudooutcome_remainders}. This result exhibits the product structure standard in the DML/TML literature. For $m_s$, the conditional-mean bias is the product of the errors in $\widetilde m_s$ and $\widetilde\pi_0$, divided by $\widetilde\pi_0$. Provided $\widetilde\pi_0$ is bounded away from zero, this bias is therefore second order in the preliminary estimation errors. For example, at a fixed covariate value, if both errors are $O_p(r_n)$, the conditional-mean bias is $O_p(r_n^2)$. The total error of the final estimator also depends on the error from regressing the pseudo-outcome on the covariates.

For the benefit bounds, use the pairs $(s,y)\in\{(0,0),(1,1)\}$, which correspond to the events $Y(0)=0$ and $Y(1)=1$. Within each validation fold $I_k$, separately regress $\varphi_{m_s(y)}(O)$ and $\varphi_{q_s(y)}(O)$ on $W$ for each pair, and regress $\varphi_{e_1}(O)$ on $W$ once. Denote the resulting fits by $\widehat m_s^{\mathrm{raw}}(y\mid w)$, $\widehat q_s^{\mathrm{raw}}(y\mid w)$, and $\widehat e_1^{\mathrm{raw}}(w)$. We clip $\widehat m_s^{\mathrm{raw}}(y\mid w)$ and $\widehat e_1^{\mathrm{raw}}(w)$ to $[0,1]$ to obtain $\widehat m_s(y\mid w)$ and $\widehat e_1(w)$. Set $\widehat e_0(w)=1-\widehat e_1(w)$.

To keep $\widehat q_s$ in $[0,\widehat e_s]$ and $\widehat m_s-\widehat q_s$ in $[0,\widehat e_{1-s}]$, define the interval endpoints
\begin{align}
\widehat\ell_{q,s}(w)
&=\max\{0,\widehat m_s(y\mid w)-\widehat e_{1-s}(w)\},\\
\widehat u_{q,s}(w)
&=\min\{\widehat m_s(y\mid w),\widehat e_s(w)\}.
\end{align}
We project $\widehat q_s^{\mathrm{raw}}(y\mid w)$ onto this interval,
\begin{equation}
\widehat q_s(y\mid w)
=
\min\!\left\{
\widehat u_{q,s}(w),
\max\{\widehat\ell_{q,s}(w),\widehat q_s^{\mathrm{raw}}(y\mid w)\}
\right\}.
\label{eq:s1_q_projection}
\end{equation}
The estimates for the two treatment strata are
\begin{equation}
\widehat\rho_s(y,t\mid w)
=
\begin{cases}
\widehat q_s(y\mid w), & t=s,\\
\widehat m_s(y\mid w)-\widehat q_s(y\mid w), & t\ne s.
\end{cases}
\label{eq:s1_compatible_rho}
\end{equation}
Substituting them into \eqref{eq:lower_bound}--\eqref{eq:upper_bound} gives the bounds for fold $k$,
\begin{align}
\widehat\theta^{L,k}(w)
&=
\sum_{t=0}^1
\max\{0,\widehat\rho_0(0,t\mid w)+\widehat\rho_1(1,t\mid w)-\widehat e_t(w)\},
\label{eq:s1_lower}\\
\widehat\theta^{U,k}(w)
&=
\sum_{t=0}^1
\min\{\widehat\rho_0(0,t\mid w),\widehat\rho_1(1,t\mid w)\}.
\label{eq:s1_upper}
\end{align}
\begin{algorithm}[H]
\caption{S1}
\label{alg:s1}
\begin{algorithmic}[1]
\Require Data $\{(W_i,V_i,T_i,Y_i)\}_{i=1}^n$ and number of folds $K$
\State Split the data into folds $I_1,\ldots,I_K$.
\For{each validation fold $k\in\{1,\ldots,K\}$}
\State Fit the first-stage nuisance functions $\widetilde m_s(y\mid w)$, $\widetilde q_s(y\mid w)$, $\widetilde e_t(w)$, and $\widetilde\pi_v(w)$ using $D_{-k}$.
\State Evaluate the nuisance fits on $I_k$ and construct $\varphi_{m_s(y)}(O)$ and $\varphi_{q_s(y)}(O)$ for $(s,y)\in\{(0,0),(1,1)\}$, together with $\varphi_{e_1}(O)$, using \eqref{eq:phi_m}--\eqref{eq:phi_e}.
\State On $I_k$, regress these pseudo-outcomes on $W$ to obtain $\widehat m_s^{\mathrm{raw}}(y\mid w)$, $\widehat q_s^{\mathrm{raw}}(y\mid w)$, and $\widehat e_1^{\mathrm{raw}}(w)$.
\State Clip $\widehat m_s^{\mathrm{raw}}$ and $\widehat e_1^{\mathrm{raw}}$ to $[0,1]$ to obtain $\widehat m_s$ and $\widehat e_1$, and set $\widehat e_0=1-\widehat e_1$.
\State Project $\widehat q_s^{\mathrm{raw}}$ using \eqref{eq:s1_q_projection}, then obtain $\widehat\rho_s(y,t\mid w)$ using \eqref{eq:s1_compatible_rho}.
\State Apply \eqref{eq:s1_lower}--\eqref{eq:s1_upper} to obtain $\widehat\theta^{L,k}(w)$ and $\widehat\theta^{U,k}(w)$.
\EndFor
\State Average the fold-specific bound predictions to obtain
\[
\widehat\theta^L(w)=\frac{1}{K}\sum_{k=1}^K\widehat\theta^{L,k}(w),
\qquad
\widehat\theta^U(w)=\frac{1}{K}\sum_{k=1}^K\widehat\theta^{U,k}(w).
\]
\end{algorithmic}
\end{algorithm}

\subsection{Strategy 2: Direct Smoothed-Target Estimation}
\label{sec:s2}

We construct a pseudo-outcome for each smoothed bound using the first-stage component estimates and regress it on $W$. We smooth max/min so that the bound functions are differentiable in the component probabilities. For $\delta>0$, define
\begin{equation}
\label{eq:softplus}
    \soft(x)=\delta\{\log(1+\exp(x/\delta))-\log 2\},
    \qquad
    \sigmoid(x)=\{1+\exp(-x/\delta)\}^{-1}.
\end{equation}
Here $\sigmoid(x)=\soft^{\prime}(x)$. The approximation satisfies $\sup_{x\in\mathbb R}|\soft(x)-\max\{x,0\}|\le \delta\log 2$. Using $\min\{a,b\}=b-\max\{b-a,0\}$, we obtain the smoothed targets
\begin{align}
    \theta_\delta^L(w)
    &=
    \sum_{t=0}^1
    \soft[\rho_0(0,t\mid w)+\rho_1(1,t\mid w)-e_t(w)],
    \label{eq:smooth_lower}\\
    \theta_\delta^U(w)
    &=
    \sum_{t=0}^1
    \left\{\rho_1(1,t\mid w)
    -\soft[\rho_1(1,t\mid w)-\rho_0(0,t\mid w)]\right\}.
    \label{eq:smooth_upper}
\end{align}

We obtain $\widetilde\rho_s(y,t\mid w)$ by applying \eqref{eq:rho_identity} to the nuisance estimates fitted on $D_{-k}$ and clipping the result to $[0,\widetilde e_t(w)]$. Substituting the clipped component estimates and $\widetilde e_t$ into \eqref{eq:smooth_lower}--\eqref{eq:smooth_upper} gives initial estimates of the smoothed bounds.

We combine the component pseudo-outcomes in \eqref{eq:phi_m}--\eqref{eq:phi_e} according to \eqref{eq:rho_identity},
\begin{equation}
\label{eq:phi_rho}
\varphi_{\rho_s(y,t)}(O)
=
\begin{cases}
\varphi_{q_s(y)}(O), & t=s,\\
\varphi_{m_s(y)}(O)-\varphi_{q_s(y)}(O), & t\ne s.
\end{cases}
\end{equation}

These initial estimates inherit estimation error from $\widetilde\rho_s$ and $\widetilde e_t$. We correct their first-order bias by adding the component differences $\varphi_{\rho_s(y,t)}(O)-\widetilde\rho_s(y,t\mid W)$ and $\varphi_{e_t}(O)-\widetilde e_t(W)$, weighted by the corresponding bound derivatives at the fitted values. The resulting pseudo-outcomes for estimating the smoothed bounds are

\begin{align}
\varphi_{\theta_\delta^L}(O)
&=
\sum_{t=0}^1
\Bigg\{
\soft\Big[
\widetilde\rho_0(0,t\mid W)+\widetilde\rho_1(1,t\mid W)-\widetilde e_t(W)
\Big]
\nonumber\\
&\qquad
+\sigmoid\Big[
\widetilde\rho_0(0,t\mid W)+\widetilde\rho_1(1,t\mid W)-\widetilde e_t(W)
\Big]
\Big\{
\varphi_{\rho_0(0,t)}(O)-\widetilde\rho_0(0,t\mid W)
\nonumber\\
&\qquad\qquad
+\varphi_{\rho_1(1,t)}(O)-\widetilde\rho_1(1,t\mid W)
-\big\{\varphi_{e_t}(O)-\widetilde e_t(W)\big\}
\Big\}
\Bigg\},
\label{eq:s2_phi_lower}\\
\varphi_{\theta_\delta^U}(O)
&=
\sum_{t=0}^1
\Bigg\{
\widetilde\rho_1(1,t\mid W)
-\soft\Big[
\widetilde\rho_1(1,t\mid W)-\widetilde\rho_0(0,t\mid W)
\Big]
\nonumber\\
&\qquad
+\sigmoid\Big[
\widetilde\rho_1(1,t\mid W)-\widetilde\rho_0(0,t\mid W)
\Big]
\Big\{
\varphi_{\rho_0(0,t)}(O)-\widetilde\rho_0(0,t\mid W)
\Big\}
\nonumber\\
&\qquad
+\Big\{
1-\sigmoid\Big[
\widetilde\rho_1(1,t\mid W)-\widetilde\rho_0(0,t\mid W)
\Big]
\Big\}
\Big\{
\varphi_{\rho_1(1,t)}(O)-\widetilde\rho_1(1,t\mid W)
\Big\}
\Bigg\}.
\label{eq:s2_phi_upper}
\end{align}

Conditional on the first-stage training data, these corrections cancel the terms linear in the component estimation errors. The remaining bias consists of the component remainders in Proposition~\ref{prop:component_means} and a quadratic Taylor remainder, as derived in Appendix~\ref{app:s2_conditional_mean}. Regressing \eqref{eq:s2_phi_lower} and \eqref{eq:s2_phi_upper} on $W$ within $I_k$ gives the raw fold predictions $\widehat\theta_\delta^{j,k,\mathrm{raw}}$, for $j\in\{L,U\}$. Let $\widehat\theta_\delta^{j,k}$ be their clipped values in $[0,1]$. Averaging these values across folds gives $\widehat\theta_\delta^j$.

\begin{algorithm}[H]
\caption{S2}
\label{alg:s2}
\begin{algorithmic}[1]
\Require Data $\{(W_i,V_i,T_i,Y_i)\}_{i=1}^n$, number of folds $K$, and smoothing parameter $\delta$
\State Split the data into folds $I_1,\ldots,I_K$.
\For{each validation fold $k\in\{1,\ldots,K\}$}
\State Fit the first-stage nuisance functions $\widetilde m_s(y\mid w)$, $\widetilde q_s(y\mid w)$, $\widetilde e_t(w)$, and $\widetilde\pi_v(w)$ using $D_{-k}$.
\State Evaluate the nuisance fits on $I_k$. Apply \eqref{eq:rho_identity} and clip the results to $[0,\widetilde e_t(w)]$ to obtain $\widetilde\rho_s(y,t\mid w)$.
\State Construct $\varphi_{m_s(y)}(O)$ and $\varphi_{q_s(y)}(O)$ for $(s,y)\in\{(0,0),(1,1)\}$, together with $\varphi_{e_t}(O)$ and $\varphi_{\rho_s(y,t)}(O)$, using \eqref{eq:phi_m}--\eqref{eq:phi_e} and \eqref{eq:phi_rho}.
\State Construct $\varphi_{\theta_\delta^L}(O)$ and $\varphi_{\theta_\delta^U}(O)$ using \eqref{eq:s2_phi_lower}--\eqref{eq:s2_phi_upper}.
\State On $I_k$, regress $\varphi_{\theta_\delta^L}(O)$ and $\varphi_{\theta_\delta^U}(O)$ on $W$ to obtain the raw fold-specific predictions $\widehat\theta_\delta^{L,k,\mathrm{raw}}(w)$ and $\widehat\theta_\delta^{U,k,\mathrm{raw}}(w)$.
\State Clip each raw bound prediction by setting
\[
\widehat\theta_\delta^{j,k}(w)
=
\min\{1,\max\{0,\widehat\theta_\delta^{j,k,\mathrm{raw}}(w)\}\},
\qquad j\in\{L,U\}.
\]
\EndFor
\State Average the clipped fold-specific predictions to obtain
\[
\widehat\theta_\delta^L(w)
=
\frac{1}{K}\sum_{k=1}^K\widehat\theta_\delta^{L,k}(w),
\qquad
\widehat\theta_\delta^U(w)
=
\frac{1}{K}\sum_{k=1}^K\widehat\theta_\delta^{U,k}(w).
\]
\end{algorithmic}
\end{algorithm}

\subsection{Error Bounds}
\label{sec:theory}
Let $P_W$ denote the marginal distribution of $W$ and, for $f\in L_p(P_W)$, write
\[
\|f\|_p=\left\{\int_{\mathcal W}|f(w)|^p\,dP_W(w)\right\}^{1/p}.
\]
Thus $\|\widehat\theta^j-\theta^j\|_2^2$ is the squared error averaged over the covariate distribution. We assume that $O_1,\ldots,O_n$ are independent draws from the distribution of $O$, that the folds are formed independently of the observations, and that $K$ is fixed with each fold containing a fixed proportion of the sample. Let $g$ denote a second-stage regression target. For Strategy~1, $g\in\{m_0(0\mid\cdot),m_1(1\mid\cdot),q_0(0\mid\cdot),q_1(1\mid\cdot),e_1\}$. For Strategy~2, $g\in\{\theta_\delta^L,\theta_\delta^U\}$. In fold $k$, let $\varphi_g$ be the pseudo-outcome constructed from $D_{-k}$ and define
\[
\mu_g(w)=\E\{\varphi_g(O)\mid W=w,D_{-k}\}.
\]
Conditional on $D_{-k}$, $\mu_g$ is the response mean in the regression on $I_k$. With the true nuisance functions, $\mu_g=g$. With estimated nuisance functions, $\mu_g-g$ is the conditional-mean bias.

For S1, endpoint error is controlled by component error.
\begin{lemma}[Strategy 1 error propagation]
\label{lem:s1_error}
For a fixed fold $k$, let $\rhohat_0(0,t\mid w)$, $\rhohat_1(1,t\mid w)$, and $\widehat e_t(w)$ be arbitrary estimates of $\rho_0(0,t\mid w)$, $\rho_1(1,t\mid w)$, and $e_t(w)$. Obtain $\widehat\theta^{L,k}$ and $\widehat\theta^{U,k}$ by applying the maps in \eqref{eq:s1_lower}--\eqref{eq:s1_upper}. Then
\begin{align}
    \|\widehat\theta^{L,k}-\theta^L\|_2^2
    &\le 6\sum_{t=0}^1\left(
    \|\rhohat_0(0,t)-\rho_0(0,t)\|_2^2+
    \|\rhohat_1(1,t)-\rho_1(1,t)\|_2^2+
    \|\widehat e_t-e_t\|_2^2\right),\label{eq:s1_lower_error}\\
    \|\widehat\theta^{U,k}-\theta^U\|_2^2
    &\le 4\sum_{t=0}^1\left(
    \|\rhohat_0(0,t)-\rho_0(0,t)\|_2^2+
    \|\rhohat_1(1,t)-\rho_1(1,t)\|_2^2\right).\label{eq:s1_upper_error}
\end{align}
\end{lemma}
The proof is in Appendix~\ref{app:s1_error_proof}.

We use the following conditions to obtain regression guarantees for both strategies.
\begin{assumption}[Uniform overlap]
\label{ass:uniform_overlap}
There is a constant $0<c<1/2$ such that $\pi_v(w)\ge c$ and $\lambda_s(w)\ge c$ for every $w$ on the support under study and all $v,s\in\{0,1\}$.
\end{assumption}

\begin{assumption}[First-stage probability ranges]
\label{ass:first_stage_error}
In every fold, the first-stage probability estimates take values in $[0,1]$, with $\widetilde e_0=1-\widetilde e_1$, and $\widetilde\pi_v(w)\in[c,1-c]$ on the support under study.
\end{assumption}

Collect the nuisance functions needed for the benefit bounds in
\[
\eta_0(w)=\big\{\pi_0(w),\pi_1(w),m_0(0\mid w),m_1(1\mid w),q_0(0\mid w),q_1(1\mid w),e_1(w)\big\}.
\]
Let $\widetilde\eta^{(-k)}$ be the corresponding first-stage fits on $D_{-k}$. Define
\begin{equation}
\varepsilon_n
=
\max_{1\le k\le K}\max_{1\le\ell\le7}
\|\widetilde\eta_\ell^{(-k)}-\eta_{0,\ell}\|_4.
\label{eq:nuisance_error}
\end{equation}
By Proposition~\ref{prop:component_means} and H\"older's inequality,
\[
\|\mu_g-g\|_2^2\le C\varepsilon_n^4
\]
for each second-stage component regression in Strategy~1.

Let $R$ be the total number of fold-specific second-stage regressions. S1 fits five targets per fold, so $R=5K$. S2 fits two targets per fold, so $R=2K$.

\begin{assumption}[Second-stage regression classes and fitting]
\label{ass:second_stage_error}
For each target $g$, let $\mathcal F_g\subset L_2(P_W)$ be a nonempty, separable, closed, convex class. The class is deterministic and may depend on $n$ and, for S2, on $\delta$. Assume that
\[
\sup_{f\in\mathcal F_g}\|f\|_\infty\le M
\]
for a common constant $M\ge1$ that does not depend on $n$, the fold, or $\delta$. The raw second-stage fit satisfies
\[
\widehat g^{\mathrm{raw}}\in\arg\min_{f\in\mathcal F_g}\frac{1}{|I_k|}\sum_{i\in I_k}\{\varphi_g(O_i)-f(W_i)\}^2.
\]
\end{assumption}

Define the squared approximation error by
\begin{equation}
b_g^2=\inf_{f\in\mathcal F_g}\|f-g\|_2^2.
\label{eq:oracle_epsilon}
\end{equation}
Let $r_{n,g}$ be the localized Rademacher critical radius defined in Appendix~\ref{app:oracle_learning}. The terms $b_g^2$ and $r_{n,g}^2/M^2$ represent approximation and learning error. If $g\in\mathcal F_g$, then $b_g^2=0$.

Applying the squared-loss result of \citet{foster2023orthogonal} within each fold and taking a union bound gives the following inequality simultaneously for all $R$ regressions, with probability at least $1-\alpha$.
\begin{equation}
\|\widehat g^{\mathrm{raw}}-g\|_2^2
\le C\left\{
\underbrace{b_g^2+\frac{r_{n,g}^2}{M^2}+\frac{\log(R/\alpha)}{n}}_{\text{second-stage oracle}}
+\underbrace{\|\mu_g-g\|_2^2}_{\text{first-stage mean bias}}
\right\}.
\label{eq:oracle_regression_bound}
\end{equation}
The last term is the squared bias from first-stage estimation. Appendix~\ref{app:oracle_learning} gives the proof.

\begin{theorem}[Strategy 1 error bound]
\label{thm:s1_full}
Let $b_n^2$ and $r_n^2$ be the maxima of $b_g^2$ and $r_{n,g}^2$ over the $5K$ fold-specific S1 regressions, and set $R=5K$. Under Assumptions~\ref{ass:uniform_overlap}--\ref{ass:second_stage_error}, for any $0<\alpha<1$, the following bounds hold with probability at least $1-\alpha$.
\begin{align}
\|\widehat\theta^L-\theta^L\|_2^2
&\le C_L\left\{
\underbrace{b_n^2+\frac{r_n^2}{M^2}+\frac{\log(R/\alpha)}{n}}_{\text{second-stage oracle}}
+\underbrace{\varepsilon_n^4}_{\text{first-stage nuisance}}
\right\},\label{eq:s1_full_lower}\\
\|\widehat\theta^U-\theta^U\|_2^2
&\le C_U\left\{
\underbrace{b_n^2+\frac{r_n^2}{M^2}+\frac{\log(R/\alpha)}{n}}_{\text{second-stage oracle}}
+\underbrace{\varepsilon_n^4}_{\text{first-stage nuisance}}
\right\}.\label{eq:s1_full_upper}
\end{align}
The constants depend only on $c$, $M$, and the fixed fold proportions.
\end{theorem}
The proof is in Appendix~\ref{app:s1_rate_proof}. For S2, the conditional-mean bias is bounded by the smaller of $C\delta^{-1}\varepsilon_n^2$ and $C\varepsilon_n$. Squaring gives the nuisance term below. Appendix~\ref{app:s2_conditional_mean} gives the derivation. Smoothing adds squared bias of order $\delta^2$.

\begin{theorem}[Strategy 2 error bound]
\label{thm:s2_error}
For a deterministic $0<\delta\le1$ and each $j\in\{L,U\}$, let $b_{n,j}^2$ and $r_{n,j}^2$ be the maxima of $b_g^2$ and $r_{n,g}^2$ over the $K$ fold-specific regressions with target $\theta_\delta^j$, and set $R=2K$. Under Assumptions~\ref{ass:uniform_overlap}--\ref{ass:second_stage_error}, for any $0<\alpha<1$, the following bounds hold with probability at least $1-\alpha$.
\begin{align}
\|\widehat\theta^L_\delta-\theta^L\|_2^2
&\le 2C_L\left\{
\underbrace{b_{n,L}^2+\frac{r_{n,L}^2}{M^2}+\frac{\log(R/\alpha)}{n}}_{\text{second-stage oracle}}
+\underbrace{\min\{\delta^{-2}\varepsilon_n^4,\varepsilon_n^2\}}_{\text{first-stage nuisance}}
\right\}
+\underbrace{8\delta^2\log^2 2}_{\text{smoothing bias bound}},\label{eq:s2_sharp_lower_error}\\
\|\widehat\theta^U_\delta-\theta^U\|_2^2
&\le 2C_U\left\{
\underbrace{b_{n,U}^2+\frac{r_{n,U}^2}{M^2}+\frac{\log(R/\alpha)}{n}}_{\text{second-stage oracle}}
+\underbrace{\min\{\delta^{-2}\varepsilon_n^4,\varepsilon_n^2\}}_{\text{first-stage nuisance}}
\right\}
+\underbrace{8\delta^2\log^2 2}_{\text{smoothing bias bound}}.\label{eq:s2_sharp_upper_error}
\end{align}
The constants depend only on $c$, $M$, and the fixed fold proportions and are uniform over $0<\delta\le1$. The approximation errors and critical radii may depend on $\delta$.
\end{theorem}
The proof is in Appendix~\ref{app:s2_error_proof}. With fixed $K$ and $\alpha_n=n^{-2}$, the logarithmic term is $O(\log n/n)$ and the bounds hold with probability tending to one. S1 is consistent if
\[
\varepsilon_n\xrightarrow{p}0,
\qquad
b_n^2+\frac{r_n^2}{M^2}\to0.
\]
S2 is consistent if $\delta_n\to0$ and, for $j\in\{L,U\}$,
\[
\varepsilon_n\xrightarrow{p}0,
\qquad
b_{n,j}^2+\frac{r_{n,j}^2}{M^2}\to0,
\]
where $b_{n,j}^2$ and $r_{n,j}^2$ are evaluated at $\delta_n$.

\paragraph{Comparison of S1 and S2}
The second-stage terms are not directly comparable because the two strategies regress different targets. For the same first-stage fits, Assumption~\ref{ass:first_stage_error} gives $\varepsilon_n\le1$, and
\[
\min\{\delta^{-2}\varepsilon_n^4,
\varepsilon_n^2\}
\ge\varepsilon_n^4.
\]
Thus the displayed S2 bound has a nuisance term no smaller than the S1 bound and also includes smoothing bias. The bounds do not order total error because the second-stage terms and constants differ.

\section{Numerical Study}
\label{sec:simulations}

\subsection{Simulation details}
Covariates are independent truncated standard normal draws on $[-3,3]^{10}$. The simulation includes latent confounding in the observational treatment choice.  A latent unobserved factor $U\in\{-1,1\}$, independent of $W$, affects both potential outcomes and observational treatment choice, with $\PP(U=1)=\PP(U=-1)=1/2$. Study participation follows
\[
    \PP(V=0\mid W=w)=\expit(c_V-\gamma^\top w),
    \qquad c_V=\operatorname{logit}(0.25),
\]
The trial probability is $0.25$ at $W=0$, and the observational source comprises roughly three quarters of the data overall. These proportions are similar to those in our Women's Health Initiative (WHI) application in Section~\ref{sec:whi}. Trial treatment is randomized with probability $1/2$, so the known trial assignment probabilities satisfy $\lambda_1(w)=\lambda_0(w)=1/2$. In the observational sample,
\[
    \PP(T=1\mid V=1,W=w,U=u)=\expit(\alpha^\top w+u).
\]
Potential outcomes satisfy
\[
    \PP\{Y(0)=1\mid W=w,U=u\}=\expit(\beta_0^\top w+0.25u),
\]
\[
    \PP\{Y(1)=1\mid W=w,U=u\}=\expit(\beta_1^\top w+0.5+1.25u).
\]
The coefficient vectors used in the reported simulations are
\[
\begin{aligned}
\alpha &=(0.80,-0.55,0.45,-0.30,0.20,-0.15,0.12,-0.10,0.08,-0.06),\\
\gamma &=(0.45,-0.30,0.20,-0.15,0.10,-0.08,0.06,-0.05,0.04,-0.03),\\
\beta_0 &=(-0.55,0.40,-0.30,0.22,-0.15,0.12,-0.10,0.08,-0.06,0.05),\\
\beta_1 &=(0.65,-0.15,0.55,0.05,0.40,0.28,-0.08,0.18,-0.04,0.12).
\end{aligned}
\]

The primary comparison uses $n\in\{5000,10000,20000\}$ and $\delta=0.01$ for Strategy~2. We use $B=100$ Monte Carlo replicates and two-fold cross-fitting. We fit the nuisance and second-stage regressions using SuperLearner \citep{vanderlaan2007superlearner}, which uses cross-validation to combine predictions from GLM, MARS \citep{friedman1991multivariate}, XGBoost \citep{chen2016xgboost}, and LightGBM \citep{ke2017lightgbm}. For computational stability, we truncate the first-stage source, treatment, and conditional outcome probability predictions, as well as the S1 second-stage predictions of $e_1(w)$, to $[0.01,0.99]$.

We assess accuracy using a fixed evaluation sample of size $q=10^6$ drawn from the distribution of $W$ and shared across all replicates and both strategies. Averaging errors over these evaluation points approximates integration over that distribution. Let $W_1^*,\ldots,W_q^*$ denote the evaluation points. For each bound $j\in\{L,U\}$, let $\widehat\theta_b^j(w)$ denote the estimate of $\theta^j(w)$ in replicate $b$, for $b=1,\ldots,B$. At each evaluation point, the mean estimate across replicates is
\[\bar\theta^j(W_i^*)=\frac{1}{B}\sum_{b=1}^B\widehat\theta_b^j(W_i^*),\qquad i=1,\ldots,q.\]
We measure systematic error by averaging the squared differences between this mean estimate and the true bound,
\[\mathrm{iBias}^2=\frac{1}{q}\sum_{i=1}^q\{\bar\theta^j(W_i^*)-\theta^j(W_i^*)\}^2.\]
We measure variability by averaging the sample variance across evaluation points,
\[\mathrm{iVar}=\frac{1}{q}\sum_{i=1}^q\left[\frac{1}{B-1}\sum_{b=1}^B\{\widehat\theta_b^j(W_i^*)-\bar\theta^j(W_i^*)\}^2\right].\]
We report their sum as
\[\mathrm{iMSE}=\mathrm{iBias}^2+\mathrm{iVar}.\]

\subsection{Results}
\begin{figure}[H]
\centering
\includegraphics[width=0.92\textwidth]{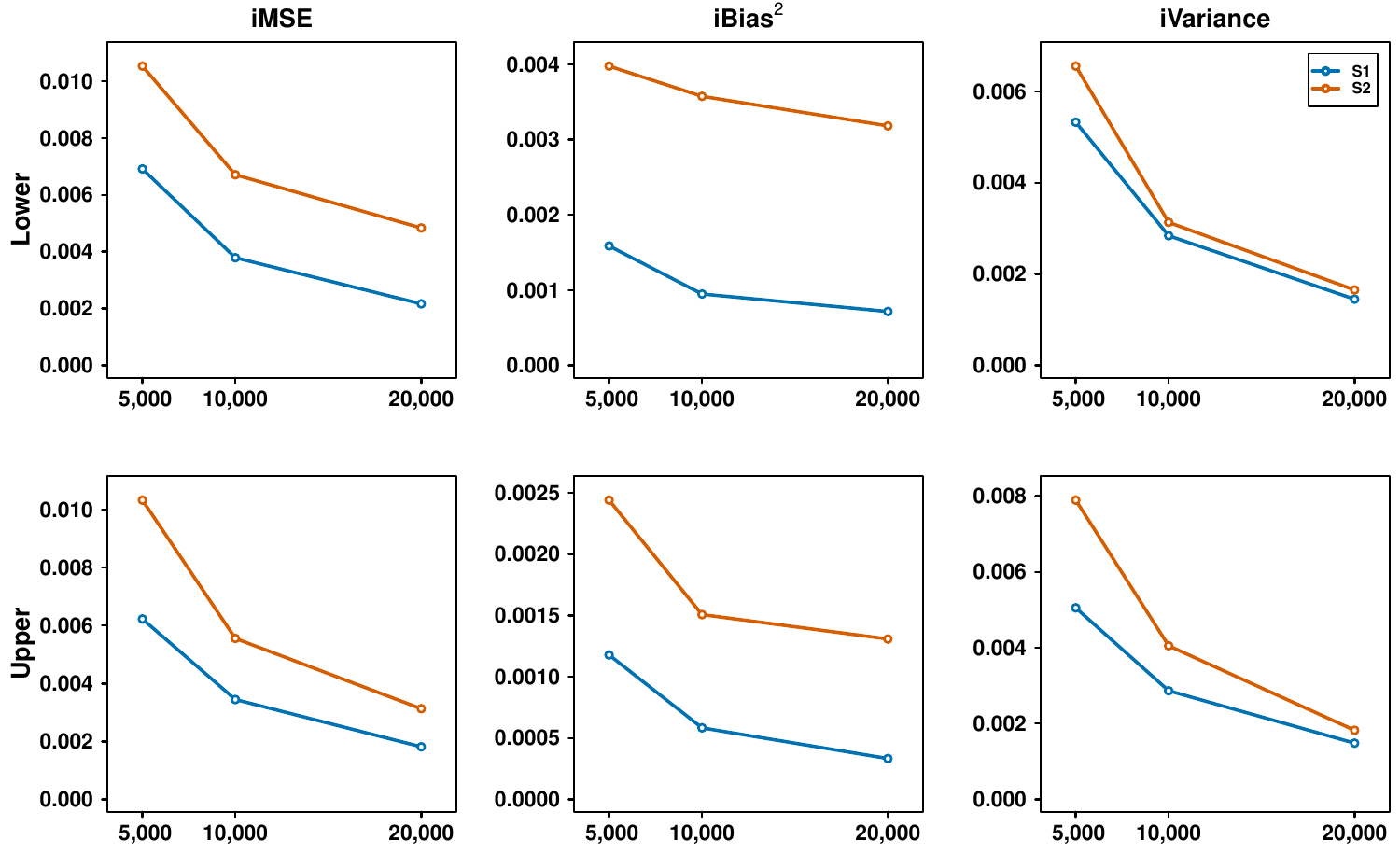}
\caption{Integrated error metrics across sample sizes for Strategy~1 and Strategy~2. Columns show iMSE, integrated squared bias, and integrated variance, respectively. The top row corresponds to the lower bound and the bottom row to the upper bound. The horizontal axis is sample size and the vertical axis reports each integrated error metric on its original scale.}
\label{fig:metric_decomp}
\end{figure}

For both bounds and all three sample sizes, Strategy~1 has lower integrated MSE than Strategy~2, with smaller squared bias and variance (Table~\ref{tab:main_scaling}). Relative to Strategy~2, the iMSE reduction across sample sizes ranges from $34\%$ to $55\%$ for the lower bound and from $38\%$ to $42\%$ for the upper bound. The table reports errors multiplied by $10^3$. Figure~\ref{fig:metric_decomp} shows the decomposition on the original scale.

Both strategies improve as the sample size increases. The absolute iMSE gap narrows for both bounds, largely because the variance difference shrinks. For the lower bound, squared bias accounts for most of the gap at all three sample sizes. For the upper bound, variance contributes more at the two smaller sample sizes, while squared bias contributes more at the largest.

\begin{table}[H]
\centering
\begin{tabular}{llrrrrrr}
\toprule
 & & \multicolumn{3}{c}{Lower bound} & \multicolumn{3}{c}{Upper bound}\\
$n$ & Method & iMSE & iBias$^2$ & iVar & iMSE & iBias$^2$ & iVar\\
\midrule
5000 & S1 & 6.911 & 1.586 & 5.325 & 6.228 & 1.177 & 5.051\\
5000 & S2 & 10.528 & 3.976 & 6.552 & 10.332 & 2.440 & 7.892\\
10000 & S1 & 3.786 & 0.948 & 2.838 & 3.446 & 0.583 & 2.864\\
10000 & S2 & 6.705 & 3.575 & 3.131 & 5.556 & 1.506 & 4.049\\
20000 & S1 & 2.163 & 0.715 & 1.448 & 1.814 & 0.333 & 1.482\\
20000 & S2 & 4.833 & 3.182 & 1.651 & 3.129 & 1.307 & 1.821\\
\bottomrule
\end{tabular}
\caption{Integrated errors against the true fused bounds, multiplied by $10^3$. Strategy~2 uses $\delta=0.01$. Each entry uses $100$ replicates and the same fixed evaluation grid.}
\label{tab:main_scaling}
\end{table}

\begin{figure}[H]
\centering
\includegraphics[width=0.92\textwidth]{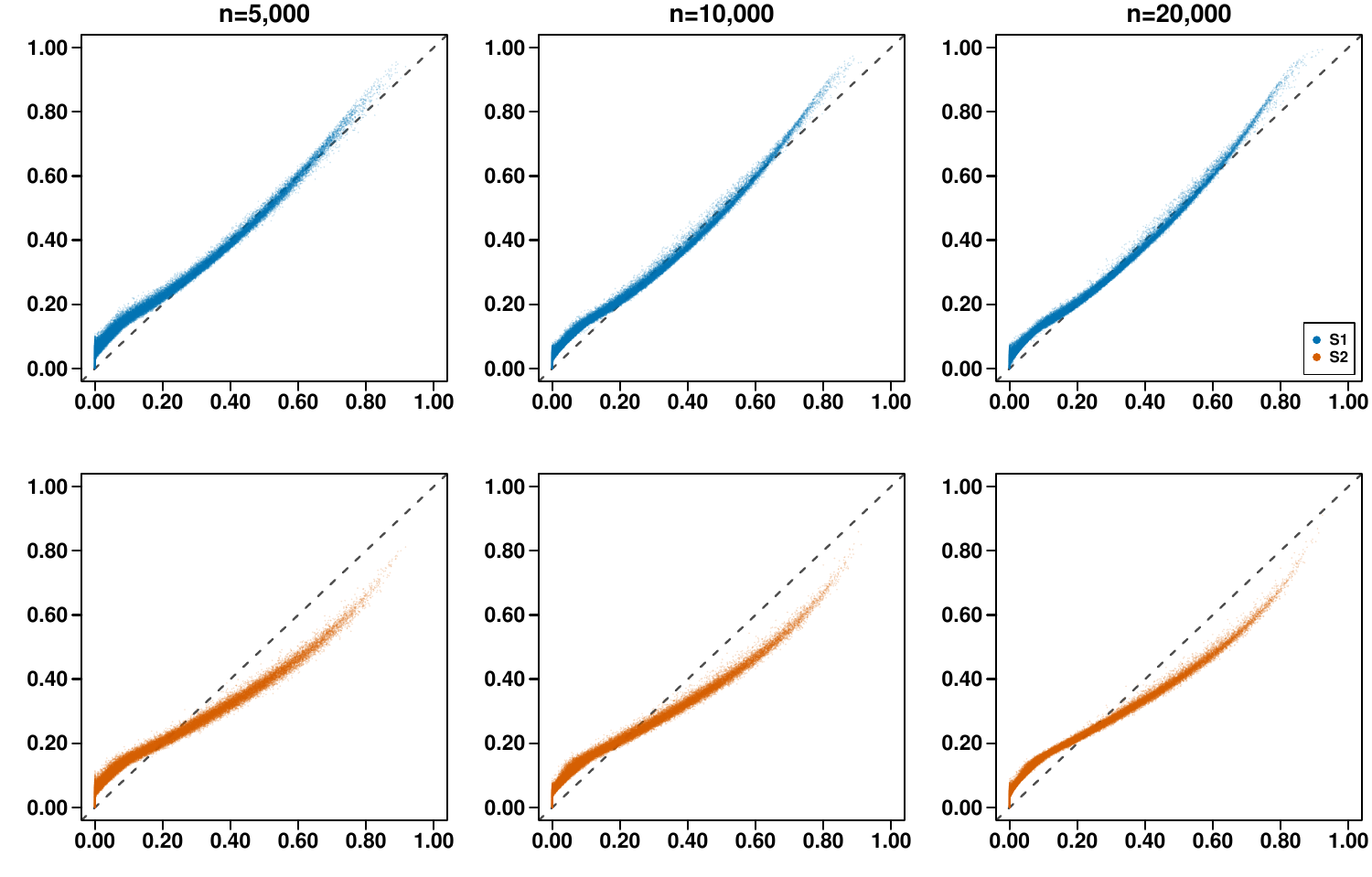}
\caption{Monte Carlo mean estimates versus true lower bounds across sample sizes at $\delta=0.01$. The horizontal axis is the true conditional lower bound and the vertical axis is the corresponding Monte Carlo mean estimated lower bound. Each point represents one of a fixed subsample of $50{,}000$ evaluation points, with estimates averaged over 100 Monte Carlo replicates. Columns correspond to $n=5000$, $10000$, and $20000$. The rows show Strategy~1 and Strategy~2. The dashed diagonal denotes equality between the estimate and the truth.}
\label{fig:scatter_lower_by_n}
\end{figure}

Figure~\ref{fig:scatter_lower_by_n} compares the Monte Carlo mean estimates with the true lower bounds. The curves move closer to the diagonal as sample size increases, but systematic departures remain. For Strategy~1, small true lower bounds tend to be overestimated and large lower bounds underestimated. Strategy~2 shows more pronounced curvature. The corresponding upper-bound scatterplots are shown in Figure~\ref{fig:scatter_upper_by_n} in Appendix~\ref{app:additional_sim_figs}.

Figure~\ref{fig:delta_sensitivity} in Appendix~\ref{app:additional_sim_figs} compares five values of $\delta$ using the same datasets and folds. At each value of $\delta$, iMSE decreases with sample size for both bounds. For the lower bound, iMSE varies little across the four values up to $\delta=0.02$, and the primary choice of $\delta=0.01$ is close to the minimum at each sample size. Increasing $\delta$ from $0.01$ to $0.05$ raises the lower-bound iMSE most clearly at the two larger sample sizes. For the upper bound, iMSE increases with $\delta$ at all three sample sizes.

\subsection{Misspecification sensitivity}
As a working-model misspecification sensitivity analysis, we also refit both strategies using main-effects GLMs on either the original covariates or nonlinear transformations of the covariates adapted from \citet{kang2007demystifying}. The data-generating mechanism continued to depend on the original $W$, while all first- and second-stage regressions were fit as main-effects GLMs using either the original $W$ or transformed covariates $X$, where $X_1=\exp(W_1/2)$, $X_2=W_2/\{1+\exp(W_1)\}+10$, $X_3=(W_1W_3/25+0.6)^3$, $X_4=(W_2+W_4+20)^2$, and $X_j=W_j$ for $j=5,\ldots,10$. 

In both covariate analyses, main-effects GLMs replace the flexible learners used in Table~\ref{tab:main_scaling}. This sensitivity analysis uses the same DGP, datasets, folds, and seeds as the primary simulation, with $100$ replicates at each sample size and $\delta=0.01$ for Strategy~2. All errors are evaluated against the same true fused bounds and use the $B-1$ variance convention defined above.

With the original covariates $W$, Strategy~1 has lower iMSE for both bounds at every sample size (Table~\ref{tab:misspecification}). Using the transformed covariates $X$ increases iMSE for both strategies. For the lower bound, Strategy~2's iMSE is $43\%$ to $138\%$ higher than Strategy~1's with $W$, and only $4\%$ to $14\%$ higher with $X$. For the upper bound, the ranking reverses at every sample size, with Strategy~2 attaining $3\%$ to $4\%$ lower iMSE than Strategy~1 with $X$. These results show that the relative performance of the two strategies can change under working-model distortion.

\begin{table}[H]
\centering
\begin{tabular}{llrrrr}
\toprule
Covariates & $n$ & Bound & S1 iMSE & S2 iMSE & S2/S1\\
\midrule
Original $W$ & 5000 & Lower & 6.190 & 8.842 & 1.428\\
Original $W$ & 5000 & Upper & 5.411 & 8.170 & 1.510\\
Original $W$ & 10000 & Lower & 3.548 & 6.424 & 1.810\\
Original $W$ & 10000 & Upper & 3.087 & 4.684 & 1.517\\
Original $W$ & 20000 & Lower & 2.108 & 5.014 & 2.379\\
Original $W$ & 20000 & Upper & 1.643 & 2.602 & 1.584\\
Transformed $X$ & 5000 & Lower & 20.123 & 22.903 & 1.138\\
Transformed $X$ & 5000 & Upper & 17.010 & 16.350 & 0.961\\
Transformed $X$ & 10000 & Lower & 17.085 & 18.771 & 1.099\\
Transformed $X$ & 10000 & Upper & 12.728 & 12.290 & 0.966\\
Transformed $X$ & 20000 & Lower & 15.567 & 16.179 & 1.039\\
Transformed $X$ & 20000 & Upper & 10.320 & 9.910 & 0.960\\
\bottomrule
\end{tabular}
\caption{Working-model misspecification sensitivity under the same DGP as the primary simulation. Both stages use main-effects GLMs. Integrated MSE entries are multiplied by $10^3$ and use $100$ replicates. Strategy~2 uses $\delta=0.01$.}
\label{tab:misspecification}
\end{table}

\section{WHI Data Application}
\label{sec:whi}

\subsection{Data and Design}

We apply the estimators to the Women's Health Initiative (WHI) study, which combines the randomized estrogen-plus-progestin (E+P) trial ($V=0$) and the observational study ($V=1$) \citep{whi1998design}. In the trial, $T$ records randomized assignment to E+P or placebo, irrespective of subsequent adherence. In the observational study, treatment is current combined E+P use versus never use of either combined E+P or unopposed estrogen. Women with known current unopposed-estrogen use or treatment histories outside this contrast are excluded, and treatment reports must precede or coincide with enrollment.

Both sources are restricted to women aged 50 to 79 with an intact uterus. Using screening information recorded by enrollment, we exclude women with prior breast, endometrial, or melanoma diagnoses, recent colorectal or other cancer, and myocardial infarction, stroke, or transient ischemic attack in the preceding six months.

The baseline covariates, recorded at or before enrollment, are age, BMI, race/ethnicity, diabetes, deep-vein thrombosis, myocardial infarction, stroke, systolic blood pressure, education, smoking status, and years since menopause. Menopause age is taken from WHI's derived measure. We exclude women with missing baseline covariates. The cohort contains $52{,}736$ women, comprising $14{,}633$ trial participants and $38{,}103$ observational participants.

We use the WHI global index as the outcome, which records the first occurrence of coronary heart disease (nonfatal myocardial infarction or coronary death), invasive breast cancer, stroke, pulmonary embolism, endometrial cancer, colorectal cancer, hip fracture, or death due to other causes \citep{rossouw2002risks,manson2013menopausal}. To use a common outcome definition across sources, we exclude silent myocardial infarction because it was not collected in the observational study. We use self-reported hospitalized pulmonary embolism in both sources \citep{whioutcomes}.

We set $Y=0$ when a qualifying event is observed within five years after enrollment and $Y=1$ when all components are observed through five years without an event. Under this coding, benefit means preventing an event that would occur without E+P, and harm means causing an event that would otherwise be avoided. Let $R$ indicate whether five-year status is observed. Women with insufficient follow-up or unresolved component status have $R=0$ and remain in the analytic cohort. Five-year status is observed for $51{,}390$ women, including $4{,}199$ with an event, and unobserved for $1{,}346$ women.

We use the estimators in Section~\ref{sec:estimators} with two-fold cross-fitting. For the trial-only comparator, we apply the bounds in Section~\ref{sec:setup} to the same fold-specific trial margin estimates used by S1 and average the resulting bounds across folds. The trial assignment probabilities are $\lambda_0=\lambda_1=1/2$, and S2 uses $\delta=0.01$.

We account for missing outcomes under the assumption $R\indep Y\mid(W,V,T)$. Thus, conditional on covariates, source, and treatment, women with observed and unobserved outcomes are assumed to have the same outcome distribution. We also require $g(W,V,T)=\PP(R=1\mid W,V,T)>0$. We estimate $g$ by regressing $R$ on $W$ within each source--treatment group using the training folds. We truncate its fitted values below at $0.05$. Let $\widehat\mu(W,V,T)$ estimate $\E(Y\mid W,V,T)$, fitted within the same groups using training observations with $R=1$. We form the adjusted response
\[
\widehat\mu(W,V,T)
+
\frac{R}{\widehat g(W,V,T)}
\{Y-\widehat\mu(W,V,T)\}.
\]
The residual term is evaluated only when $R=1$. For women with missing outcomes, the response is the fitted outcome probability. For women with observed outcomes, we add the residual weighted by the inverse estimated observation probability. The component pseudo-outcomes use the same adjustment for the relevant outcome indicator and its fitted probability.

\subsection{Results}
\label{sec:whi_results}

\subsubsection*{Comparison of estimated bounds}
Across all women, the mean S1 benefit-interval width is $5.6$ percentage points, compared with $6.6$ for trial-only and $8.2$ for S2. S1 is therefore $15.4\%$ narrower than trial-only and $31.9\%$ narrower than S2 on average. For harm, the mean widths are $5.6$, $6.6$, and $8.1$ percentage points, respectively, giving a $30.9\%$ reduction relative to S2.

Table~\ref{tab:whi_bounds} summarizes the mean estimated CATE and the mean benefit and harm bounds within quartiles of estimated CATE.

\begin{table}[H]
\centering
\begin{tabular}{lllr r}
\toprule
CATE quartile & Mean CATE & Method & Benefit bounds & Harm bounds\\
\midrule
Lowest & $-3.26$ & S1 & $[1.24,6.85]$ & $[4.50,10.11]$\\
 & & S2 & $[0.15,8.22]$ & $[3.41,11.48]$\\
 & & Trial-only & $[0.15,6.87]$ & $[3.41,10.13]$\\
\midrule
Second & $-1.44$ & S1 & $[1.07,5.88]$ & $[2.51,7.32]$\\
 & & S2 & $[0.24,7.29]$ & $[1.69,8.73]$\\
 & & Trial-only & $[0.11,5.89]$ & $[1.56,7.34]$\\
\midrule
Third & $-0.57$ & S1 & $[1.31,7.17]$ & $[1.88,7.73]$\\
 & & S2 & $[0.25,8.74]$ & $[0.82,9.31]$\\
 & & Trial-only & $[0.33,7.18]$ & $[0.89,7.75]$\\
\midrule
Highest & $1.31$ & S1 & $[2.60,8.71]$ & $[1.29,7.40]$\\
 & & S2 & $[1.11,10.37]$ & $[0.29,9.07]$\\
 & & Trial-only & $[1.66,8.75]$ & $[0.35,7.44]$\\
\bottomrule
\end{tabular}
\caption{Mean estimated CATE and bounds on benefit and harm for E+P versus no E+P, within quartiles of estimated CATE. Each group contains $13{,}184$ women and is the same for all three methods. CATE is in percentage points and bound endpoints are in percent. Each endpoint is averaged across women in the corresponding CATE quartile.}
\label{tab:whi_bounds}
\end{table}

Women in the highest CATE quartile had a mean estimated CATE of $1.31$ percentage points. Of the $13{,}184$ women in this group, $13{,}114$ had positive estimated CATEs, so a rule assigning E+P whenever the estimated CATE is positive would treat nearly all of them. Their mean S1 benefit bounds were $[2.60\%,8.71\%]$, while their mean harm bounds were $[1.29\%,7.40\%]$. A positive CATE means that the probability of benefit exceeds the probability of harm, but both probabilities can be larger than 7\%. The estimated harm bounds therefore provide information relevant to decisions that also take account of the risk of treatment-induced harm. Across increasing CATE quartiles, the mean S1 harm lower bound decreases, but the benefit bounds and harm upper bound do not change monotonically. Higher estimated CATE therefore does not imply uniformly higher estimated benefit bounds or lower estimated harm bounds.

\begin{figure}[H]
\centering
\includegraphics[width=0.98\textwidth]{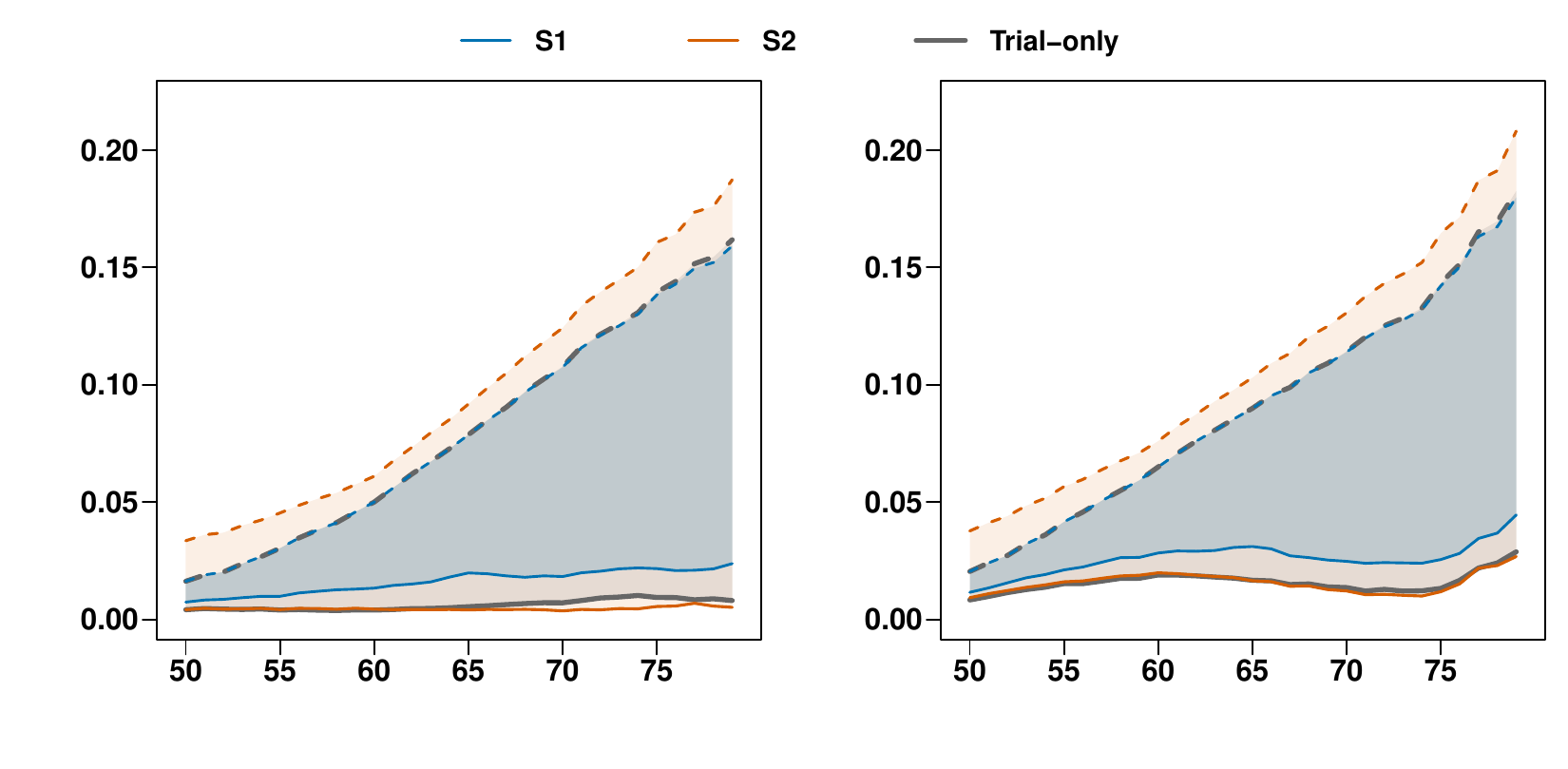}
\caption{Mean bounds on the probabilities of benefit (left) and harm (right) for S1 (blue), S2 (orange), and the trial-only estimator (gray). The horizontal axis is baseline age in years, and the vertical axis is probability. Solid and dashed curves show the mean lower and upper bounds within integer-age bins, respectively, with shading between them.}
\label{fig:whi_s1_trial}
\end{figure}

Figure~\ref{fig:whi_s1_trial} shows the mean lower and upper bounds by baseline age for S1, S2, and the trial-only estimator. The mean S1 benefit and harm intervals widen with age, mainly because both upper bounds rise. The S1 benefit and harm intervals are contained in their trial-only counterparts, as ensured by the construction in Section~\ref{sec:s1}. Most of the tightening comes from the lower bounds. The benefit upper bounds coincide for $97.8\%$ of women, where both are determined by the estimated event risk without E+P.

\subsubsection*{Benefit and harm at similar CATEs}
Table~\ref{tab:whi_profiles} compares Patient~1, aged 55, and Patient~2, aged 74. Both have estimated CATEs of about $4.4$ percentage points. Patient~2's benefit and harm intervals lie entirely above Patient~1's. For harm, even Patient~2's lower bound of $9.1\%$ exceeds Patient~1's upper bound of $1.1\%$.

\begin{table}[H]
\centering
\begin{tabular}{lrr}
\toprule
 & Patient 1 & Patient 2\\
\midrule
Age, years & 55 & 74\\
BMI, $\mathrm{kg/m^2}$ & 34.1 & 26.1\\
Race/ethnicity & Other & White\\
Recorded diabetes & No & No\\
Recorded deep-vein thrombosis & No & No\\
Recorded myocardial infarction & No & No\\
Recorded stroke & No & Yes\\
Systolic blood pressure, mmHg & 112 & 156\\
Education & High school diploma/GED & Vocational/training school\\
Smoking status & Never & Past\\
Years since menopause & 3 & 42\\
\midrule
CATE, percentage points & 4.4 & 4.4\\
S1 benefit interval & $[4.4,5.5]$ & $[13.4,20.9]$\\
S1 harm interval & $[0.0,1.1]$ & $[9.1,16.5]$\\
\bottomrule
\end{tabular}
\caption{Clinical characteristics and bounds on the probabilities of benefit and harm for two women in WHI with similar estimated CATEs. CATE is in percentage points, and benefit and harm bounds are in percent.}
\label{tab:whi_profiles}
\end{table}

Table~\ref{tab:whi_extra_profiles} compares two additional women without recorded myocardial infarction, stroke, or deep-vein thrombosis. Patients~3 and~4 are aged 57 and 79, with estimated CATEs of $6.4$ and $6.5$ percentage points. Patient~4's harm lower bound of $3.1\%$ exceeds Patient~3's harm upper bound of $0.8\%$.

\begin{table}[H]
\centering
\begin{tabular}{lrr}
\toprule
 & Patient 3 & Patient 4\\
\midrule
Age, years & 57 & 79\\
BMI, $\mathrm{kg/m^2}$ & 23.3 & 24.8\\
Race/ethnicity & Other & Other\\
Recorded diabetes & No & No\\
Recorded deep-vein thrombosis & No & No\\
Recorded myocardial infarction & No & No\\
Recorded stroke & No & No\\
Systolic blood pressure, mmHg & 143 & 116\\
Education & College graduate & Some college/associate degree\\
Smoking status & Never & Past\\
Years since menopause & 8 & 31\\
\midrule
CATE, percentage points & 6.4 & 6.5\\
S1 benefit interval & $[6.4,7.2]$ & $[9.7,18.3]$\\
S1 harm interval & $[0.0,0.8]$ & $[3.1,11.8]$\\
\bottomrule
\end{tabular}
\caption{Clinical characteristics and estimated S1 bounds for Patients~3 and~4. CATEs are in percentage points, and benefit and harm bounds are in percent.}
\label{tab:whi_extra_profiles}
\end{table}

Patients~1 and~3 are both younger than 60 and within ten years of menopause, with no recorded myocardial infarction, stroke, or deep-vein thrombosis. Patient~2 reported bilateral oophorectomy at age 30--34, with a recorded menopause age of 32. She first used combined E+P at age 62 and was a current user at enrollment. Patient~4 first used E+P at age 68, approximately twenty years after menopause.

Following early oophorectomy, hormone replacement is generally recommended through the usual menopause age when no contraindication is present. Initiation decades later has a less favorable balance of benefits and risks. Patient~2 also had a recorded history of stroke, a contraindication to systemic hormone therapy \citep{nams2022hormone}.

All four patients have positive estimated CATEs, but their estimated harm upper bounds differ substantially. Under a hypothetical treatment rule that assigns E+P only when the estimated CATE is positive and the harm upper bound is below $5\%$, the rule would assign E+P to Patients~1 and~3 and withhold it from Patients~2 and~4.

Table~\ref{tab:whi_extra_groups} compares matched groups of women aged 50--59 and 70--79. For these supplementary comparisons, we select women with estimated CATEs between $3$ and $8$ percentage points and no recorded myocardial infarction, stroke, or deep-vein thrombosis. We examine whether differences in estimated harm bounds persist in this subgroup. Predictions come from models fitted to the full analytic cohort. Estimated CATEs differ by at most $0.05$ percentage point within each pair. The first comparison matches on estimated CATE alone, and the second also matches within categories of race/ethnicity, diabetes, and smoking. The third compares women aged 50--59 with systolic blood pressure below $140$ mmHg and fewer than ten years since menopause to women aged 70--79 with systolic blood pressure of at least $140$ mmHg and at least twenty years since menopause, matched on estimated CATE within race/ethnicity categories.

\begin{table}[H]
\centering
\begin{tabular}{lrrrr}
\toprule
Age, years & $n$ & Mean CATE & Mean benefit interval & Mean harm interval\\
\midrule
\multicolumn{5}{l}{Age groups matched on CATE}\\
50--59 & 161 & 4.7 & $[5.0,6.4]$ & $[0.3,1.7]$\\
70--79 & 161 & 4.7 & $[5.8,15.3]$ & $[1.1,10.7]$\\
\addlinespace
\multicolumn{5}{l}{Age groups also matched on race/ethnicity, diabetes, and smoking}\\
50--59 & 77 & 4.7 & $[5.0,6.3]$ & $[0.3,1.5]$\\
70--79 & 77 & 4.7 & $[5.5,14.6]$ & $[0.8,9.9]$\\
\addlinespace
\multicolumn{5}{l}{Age, blood pressure, and menopause groups matched on CATE and race/ethnicity}\\
50--59 & 27 & 4.5 & $[4.6,5.0]$ & $[0.1,0.5]$\\
70--79 & 27 & 4.5 & $[5.8,16.5]$ & $[1.3,12.0]$\\
\bottomrule
\end{tabular}
\caption{Matched WHI group comparisons. Mean CATE is in percentage points. The interval endpoints are averages of the woman-specific S1 bounds, in percent.}
\label{tab:whi_extra_groups}
\end{table}

Across these comparisons, the older groups had higher mean harm upper bounds despite similar mean estimated CATEs.

\section{Discussion}
\label{sec:discussion}
We developed two estimators for conditional bounds on the probabilities of benefit and harm by combining randomized and observational data. S1 estimates the identified components and applies the exact bound formula. S2 directly estimates a smoothed version of the bound using an orthogonal pseudo-outcome.

In the primary simulation with flexible learners, S1 had lower integrated MSE for both bounds at every sample size. When we fitted main-effects GLMs to transformed covariates, the gap narrowed for the lower bound and S2 had slightly lower error for the upper bound. Thus, the relative performance of the two strategies can depend on the working regression models.

In the WHI application, S1 gave narrower intervals than trial-only, mainly by raising the lower bounds. The selected women and matched age groups showed that similar estimated CATEs can accompany substantially different bounds on benefit and harm. This distinction matters when a treatment decision depends on how much risk of treatment-induced harm is acceptable.

There are several limitations. The simulation uses a binary latent factor. Broader simulation designs would better characterize the effects of overlap, confounding strength, and covariate dimension. In the WHI application, treatment was coded as randomized assignment in the trial but baseline use in the observational study. Nonadherence and changes in use during follow-up may challenge the consistency and transportability assumptions required to interpret the fused bounds as probabilities of benefit and harm from a common treatment intervention.

Future work could also consider ordered outcomes. Applying the same construction to $\one\{Y(s)\ge x\}$ gives bounds on the probability that treatment moves the outcome from below $x$ to at least $x$.

\bibliographystyle{plainnat}
\bibliography{refs}

\clearpage
\appendix

\section{Lemmas, Proofs and Derivations}
\label{app:proofs}

\subsection{Fr\'echet bound within an event}

\begin{lemma}
\label{lem:frechet}
For any events $A$, $B$, and $C$,
\[
\max\{0,\PP(A\cap C)+\PP(B\cap C)-\PP(C)\}
\le \PP(A\cap B\cap C)
\le \min\{\PP(A\cap C),\PP(B\cap C)\}.
\]
\end{lemma}

\begin{proof}
The lower bound follows by applying inclusion-exclusion inside the subset $C$. The event $A\cap B\cap C$ is the intersection of $A\cap C$ and $B\cap C$, so
\begin{align*}
\PP(A\cap B\cap C)
&=\PP(A\cap C)+\PP(B\cap C)-\PP\{(A\cap C)\cup(B\cap C)\}\\
&\ge \PP(A\cap C)+\PP(B\cap C)-\PP(C).
\end{align*}
The last inequality uses $\{(A\cap C)\cup(B\cap C)\}\subseteq C$. Since probabilities are nonnegative, this also implies the lower bound with the maximum against zero.
\[
\PP(A\cap B\cap C)
\ge
\max\{0,\PP(A\cap C)+\PP(B\cap C)-\PP(C)\}.
\]
For the upper bound, if $A\cap B\cap C$ occurs, then both $A\cap C$ and $B\cap C$ occur. Therefore
\[
\PP(A\cap B\cap C)\le \PP(A\cap C),
\qquad
\PP(A\cap B\cap C)\le \PP(B\cap C),
\]
and hence
\[
\PP(A\cap B\cap C)\le \min\{\PP(A\cap C),\PP(B\cap C)\}.
\]
\end{proof}

\subsection{Proof of Proposition~\ref{prop:frechet_bounds}}
\label{app:proof_frechet_bounds}
\begin{proof}[Proof of Proposition~\ref{prop:frechet_bounds}]
By definition $\theta(w)=\PP\{Y(1)=1,Y(0)=0\mid W=w\}$, which by the joint transportability of Assumption~\ref{ass:transportability} equals $\PP\{Y(1)=1,Y(0)=0\mid V=1,W=w\}$. Decomposing this over the two observational treatment strata,
\[
    \theta(w)
    =\sum_{t=0}^1
      \PP\{Y(0)=0,Y(1)=1,T=t\mid V=1,W=w\}.
\]
For fixed $w$ and $t$, apply Lemma~\ref{lem:frechet} under the conditional law given $(V=1,W=w)$ with $A=\{Y(0)=0\}$, $B=\{Y(1)=1\}$, and $C=\{T=t\}$. This gives
\[
\max\{0,\rho_0(0,t\mid w)+\rho_1(1,t\mid w)-e_t(w)\}
\le
\PP\{Y(0)=0,Y(1)=1,T=t\mid V=1,W=w\}
\]
and
\[
\PP\{Y(0)=0,Y(1)=1,T=t\mid V=1,W=w\}
\le
\min\{\rho_0(0,t\mid w),\rho_1(1,t\mid w)\}.
\]
Summing over $t=0,1$ gives \eqref{eq:lower_bound}--\eqref{eq:upper_bound}.

For sharpness, fix $w$ and $t$ and let $a_t=\rho_0(0,t\mid w)/e_t(w)$ and $b_t=\rho_1(1,t\mid w)/e_t(w)$ be the within-stratum marginals.  For any $p_t\in[\max\{0,a_t+b_t-1\},\,\min\{a_t,b_t\}]$, the $2\times 2$ table
\[
\begin{array}{c|cc}
 & Y(1)=1 & Y(1)=0\\
\hline
Y(0)=0 & p_t & a_t-p_t\\
Y(0)=1 & b_t-p_t & 1-a_t-b_t+p_t
\end{array}
\]
is a valid joint distribution within stratum $T=t$ with the prescribed marginals. The contribution of stratum $t$ to $\theta(w)$ is $e_t(w)p_t$. Choosing $p_t=\max\{0,a_t+b_t-1\}$ gives $e_t(w)p_t = \max\{0,\rho_0(0,t\mid w)+\rho_1(1,t\mid w)-e_t(w)\}$, and choosing $p_t=\min\{a_t,b_t\}$ gives $e_t(w)p_t = \min\{\rho_0(0,t\mid w),\rho_1(1,t\mid w)\}$. Summing over $t=0,1$ attains $\theta^L(w)$ and $\theta^U(w)$. Use the resulting potential-outcome joint distribution in the trial and assign treatment independently with probabilities $\lambda_s(w)$. This also satisfies trial randomization and joint transportability while reproducing the observed trial margins.
\end{proof}

\subsection{Equivalence to the Tian--Pearl form}
\label{app:tian_pearl_equivalence}

Let
\[
\mu_s(w)=\PP\{Y(s)=1\mid V=1,W=w\},
\qquad
p(w)=\PP(Y=1\mid V=1,W=w).
\]
By consistency,
\[
\begin{aligned}
\rho_0(0,0\mid w)+\rho_1(1,0\mid w)-e_0(w)
&=\mu_1(w)-p(w),\\
\rho_0(0,1\mid w)+\rho_1(1,1\mid w)-e_1(w)
&=p(w)-\mu_0(w).
\end{aligned}
\]
Therefore,
\[
\begin{aligned}
\theta^L(w)
&=\max\{0,\mu_1(w)-p(w)\}
  +\max\{0,p(w)-\mu_0(w)\}\\
&=\max\{0,\mu_1(w)-\mu_0(w),
          \mu_1(w)-p(w),p(w)-\mu_0(w)\}.
\end{aligned}
\]

For the upper bound, using
\[
\min(a,b)+\min(c,d)
=
\min\{a+c,a+d,b+c,b+d\},
\]
we obtain
\[
\begin{aligned}
\theta^U(w)=\min\bigl\{&
\mu_1(w),\\
&
1-\mu_0(w),\\
&
\PP(T=1,Y=1\mid V=1,W=w)
+\PP(T=0,Y=0\mid V=1,W=w),\\
&
\mu_1(w)-\mu_0(w)
+\PP(T=1,Y=0\mid V=1,W=w)\\
&\qquad
+\PP(T=0,Y=1\mid V=1,W=w)
\bigr\}.
\end{aligned}
\]
These are the conditional Tian--Pearl bounds.

\subsection{Pseudo-outcome Remainder Calculation}
\label{app:pseudooutcome_remainders}

This calculation justifies the remainder displays in Section~\ref{sec:component_pseudooutcomes}. Conditioning on $W=w$ and treating cross-fitted nuisance estimates as fixed, trial randomization cancels the known treatment probability.
\begin{align}
\E\{\varphi_{m_s(y)}(O)\mid W=w\}
&=\widetilde m_s(y\mid w)
 +\frac{\PP(V=0,T=s\mid W=w)}{\lambda_s(w)\,\widetilde\pi_0(w)}
 \{m_s(y\mid w)-\widetilde m_s(y\mid w)\}\nonumber\\
&=\widetilde m_s(y\mid w)
 +\frac{\pi_0(w)\,\lambda_s(w)}
 {\lambda_s(w)\,\widetilde\pi_0(w)}
 \{m_s(y\mid w)-\widetilde m_s(y\mid w)\}\nonumber\\
&=m_s(y\mid w)
 +\frac{\pi_0(w)-\widetilde\pi_0(w)}{\widetilde\pi_0(w)}
 \{m_s(y\mid w)-\widetilde m_s(y\mid w)\}\nonumber\\
&=m_s(y\mid w)+R_{m_s(y)}(w).
\label{eq:m_remainder}
\end{align}
The same calculation with $V=1$ gives
\begin{align}
\E\{\varphi_{q_s(y)}(O)\mid W=w\}
&=q_s(y\mid w)
 +\frac{\pi_1(w)-\widetilde\pi_1(w)}{\widetilde\pi_1(w)}
 \{q_s(y\mid w)-\widetilde q_s(y\mid w)\}\nonumber\\
&=q_s(y\mid w)+R_{q_s(y)}(w)
\label{eq:q_remainder}
\end{align}
and
\begin{align}
\E\{\varphi_{e_t}(O)\mid W=w\}
&=e_t(w)
 +\frac{\pi_1(w)-\widetilde\pi_1(w)}{\widetilde\pi_1(w)}
 \{e_t(w)-\widetilde e_t(w)\}\nonumber\\
&=e_t(w)+R_{e_t}(w).
\label{eq:e_remainder}
\end{align}
H\"older's inequality and the lower bound $\widetilde\pi_v\ge c$ give the product-rate bounds, for example
\[
    \|R_{m_s(y)}\|_2
    \le c^{-1}\|\widetilde\pi_0-\pi_0\|_4
    \|\widetilde m_s(y\mid w)-m_s(y\mid w)\|_4.
\]
By \eqref{eq:phi_rho}, the remainder for $\rho_s(y,t)$ is $R_{q_s(y)}$ when $t=s$ and $R_{m_s(y)}-R_{q_s(y)}$ otherwise. Strategy~2 uses these remainders directly. Strategy~1 fits the $m_s(y)$ and $q_s(y)$ pseudo-outcomes separately.

\subsection{Proof of Lemma~\ref{lem:s1_error}}
\label{app:s1_error_proof}

For each $t$, the positive-part function satisfies $|\max\{0,a\}-\max\{0,b\}|\le|a-b|$. Applying this inequality and then the triangle inequality gives
\begin{align*}
&\left|\max\{0,\rhohat_0(0,t\mid w)+\rhohat_1(1,t\mid w)-\widehat e_t(w)\}
-\max\{0,\rho_0(0,t\mid w)+\rho_1(1,t\mid w)-e_t(w)\}\right|\\
&\qquad\le
|\rhohat_0(0,t\mid w)-\rho_0(0,t\mid w)|
+|\rhohat_1(1,t\mid w)-\rho_1(1,t\mid w)|
+|\widehat e_t(w)-e_t(w)|.
\end{align*}
Similarly, because $(a,b)\mapsto \min\{a,b\}$ is one-Lipschitz in each coordinate,
\begin{align*}
&|\min\{\rhohat_0(0,t\mid w),\rhohat_1(1,t\mid w)\}
-\min\{\rho_0(0,t\mid w),\rho_1(1,t\mid w)\}|\\
&\qquad\le
|\rhohat_0(0,t\mid w)-\rho_0(0,t\mid w)|
+|\rhohat_1(1,t\mid w)-\rho_1(1,t\mid w)|.
\end{align*}
We sum these inequalities over the two treatment groups, square both sides, and use $(\sum_{\ell=1}^m b_\ell)^2\le m\sum_{\ell=1}^m b_\ell^2$. Integrating over $W$ gives \eqref{eq:s1_lower_error} and \eqref{eq:s1_upper_error}.

\subsection{Proof of the second-stage regression bound}
\label{app:oracle_learning}

Fix a fold $k$ and condition on $D_{-k}$. The observations in $I_k$ are independent of the fitted nuisance functions. Write $n_k=|I_k|$ and let
\[
\mathcal L_{g,k}(f)=\E[\{\varphi_g(O)-f(W)\}^2\mid D_{-k}],
\qquad
g_\mu=\arg\min_{f\in\mathcal F_g}\|f-\mu_g\|_2^2,
\qquad
g^\star=\arg\min_{f\in\mathcal F_g}\|f-g\|_2^2.
\]
Thus $g_\mu$ is the best class approximation to the actual response mean, while $g^\star$ approximates the desired target.

The probability-range and overlap conditions bound the pseudo-outcomes uniformly. For S2, $s_\delta(0)=0$ and $0\le s_\delta'\le1$ give $|s_\delta(x)|\le|x|$, and the correction weights are bounded by one. Projection onto the closed convex class gives
\[
\E_W[(g_\mu-\mu_g)(f-g_\mu)]\ge0,
\qquad f\in\mathcal F_g.
\]
Expanding the squares therefore yields
\[
\mathcal L_{g,k}(f)-\mathcal L_{g,k}(g_\mu)
=\|f-g_\mu\|_2^2+2\E_W[(g_\mu-\mu_g)(f-g_\mu)]
\ge\|f-g_\mu\|_2^2.
\]
Squared loss has curvature two, and bounded responses and candidate functions imply
\[
|\{\varphi_g-f_1(W)\}^2-\{\varphi_g-f_2(W)\}^2|
\le C(c,M)|f_1(W)-f_2(W)|.
\]
These verify first-order optimality, smoothness, strong convexity, and the Lipschitz condition for the scalar squared-loss case of Theorem~3 of \citet{foster2023orthogonal}. Separability ensures measurability.

To define the critical radius, use the difference class
\[
\mathcal H_g=\mathcal F_g-\mathcal F_g
=\{f-h:f,h\in\mathcal F_g\}.
\]
Convexity implies that every scaled difference $t(f-h)$, $0\le t\le1$, also belongs to $\mathcal H_g$. For independent signs $\xi_i$ taking values $-1$ and $1$ with equal probability and independent $W_i\sim P_W$, define the localized complexity
\[
\mathfrak R_{n_k}(\mathcal H_g,r)
=\E\left[\sup_{h\in\mathcal H_g:\,\|h\|_2\le r}
\left|\frac1{n_k}\sum_{i=1}^{n_k}\xi_i h(W_i)\right|\right].
\]
Choose a deterministic radius $r_{n,g}>0$ satisfying
\begin{equation}
\mathfrak R_{n_k}(\mathcal H_g,r_{n,g})\le\frac{r_{n,g}^2}{M},
\qquad r_{n,g}^2\ge C_0M^2\frac{\log\log(e^e n_k)}{n_k},
\label{eq:oracle_critical_radius}
\end{equation}
with a sufficiently large numerical constant $C_0$. The class $\mathcal H_g$ contains deviations from $g_\mu$ and their scaled versions, so this radius supplies the localization condition in that theorem. It follows that
\begin{equation}
\Pr\left[\|\widehat g^{\mathrm{raw}}-g_\mu\|_2^2
\le C\left\{\frac{r_{n,g}^2}{M^2}+\frac{\log(R/\alpha)}{n}\right\}
\,\middle|\,D_{-k}\right]\ge1-\frac{\alpha}{R}.
\label{eq:second_stage_projection_error}
\end{equation}
The fixed fold proportions allow $n_k$ to be replaced by $n$ in the bound. The constant depends only on $c$, $M$, and those proportions and is uniform in $\delta$.

Projecting two functions onto the same closed convex class cannot increase their $L_2$ distance, giving $\|g_\mu-g^\star\|_2\le\|\mu_g-g\|_2$. Since $b_g^2=\|g^\star-g\|_2^2$, the decomposition
\[
\widehat g^{\mathrm{raw}}-g
=(\widehat g^{\mathrm{raw}}-g_\mu)+(g_\mu-g^\star)+(g^\star-g)
\]
and $(x+y+z)^2\le3(x^2+y^2+z^2)$ give \eqref{eq:oracle_regression_bound} for each regression. Integrating over each fold's training data and taking a union bound over the $R$ regressions gives the simultaneous probability $1-\alpha$.

\subsection{Proof of Theorem~\ref{thm:s1_full}}
\label{app:s1_rate_proof}

Proposition~\ref{prop:component_means} and H\"older's inequality give $\|\mu_g-g\|_2^2\le C\varepsilon_n^4$ for every S1 regression. On the simultaneous event in Appendix~\ref{app:oracle_learning}, \eqref{eq:oracle_regression_bound} gives
\[
\|\widehat g^{\mathrm{raw}}-g\|_2^2
\le C\left\{b_n^2+\frac{r_n^2}{M^2}+\frac{\log(R/\alpha)}{n}+\varepsilon_n^4\right\}.
\]
Clipping the trial-margin and treatment-mass predictions to $[0,1]$ cannot increase their errors. The true factual joint satisfies
\[
q_s(y)\in[\max\{0,m_s(y)-e_{1-s}\},\min\{m_s(y),e_s\}].
\]
Each estimated interval endpoint moves by at most $|\widehat m_s(y)-m_s(y)|+|\widehat e_1-e_1|$, since $e_0=1-e_1$ and $\widehat e_0=1-\widehat e_1$. The projection in \eqref{eq:s1_q_projection} therefore gives
\[
|\widehat q_s(y)-q_s(y)|
\le|\widehat q_s^{\mathrm{raw}}(y)-q_s(y)|
+2|\widehat m_s(y)-m_s(y)|+2|\widehat e_1-e_1|.
\]
The counterfactual component obeys
\[
|\{\widehat m_s(y)-\widehat q_s(y)\}-\{m_s(y)-q_s(y)\}|
\le|\widehat m_s(y)-m_s(y)|+|\widehat q_s(y)-q_s(y)|.
\]
Squaring and integrating these inequalities gives the same regression-error bound, up to constants, for every component used in Lemma~\ref{lem:s1_error}. Applying that lemma within each fold and then Jensen's inequality,
\[
\left\|K^{-1}\sum_{k=1}^K\widehat\theta^{j,k}-\theta^j\right\|_2^2
\le K^{-1}\sum_{k=1}^K\|\widehat\theta^{j,k}-\theta^j\|_2^2,
\qquad j\in\{L,U\},
\]
proves \eqref{eq:s1_full_lower}--\eqref{eq:s1_full_upper} with probability at least $1-\alpha$.

\subsection{Derivation of S2 conditional means and remainder bounds}
\label{app:s2_conditional_mean}

Condition on $D_{-k}$ for one fold and suppress the fold index and the common argument $w$. The scalar inputs to the smoothing function are
\[
u_t=\rho_0(0,t)+\rho_1(1,t)-e_t,
\qquad v_t=\rho_1(1,t)-\rho_0(0,t).
\]
Define $\widetilde u_t$ and $\widetilde v_t$ by substituting the clipped first-stage components. Write the component pseudo-outcome mean biases as
\begin{align*}
B_{0,t}&=\E\{\varphi_{\rho_0(0,t)}(O)\mid W,D_{-k}\}-\rho_0(0,t),\\
B_{1,t}&=\E\{\varphi_{\rho_1(1,t)}(O)\mid W,D_{-k}\}-\rho_1(1,t),\\
B_{e,t}&=\E\{\varphi_{e_t}(O)\mid W,D_{-k}\}-e_t.
\end{align*}
These biases follow from Proposition~\ref{prop:component_means} and \eqref{eq:phi_rho}. Let
\[
T_\delta(a,b)=s_\delta(a)-s_\delta(b)-s_\delta'(a)(a-b)
\]
be the remainder after the linear correction at the fitted input $a$. Substituting the component means into \eqref{eq:s2_phi_lower}--\eqref{eq:s2_phi_upper} gives
\begin{equation}
\begin{aligned}
\mu_{\theta_\delta^L}-\theta_\delta^L
&=\sum_{t=0}^1\left[T_\delta(\widetilde u_t,u_t)
+\sigma_\delta(\widetilde u_t)(B_{0,t}+B_{1,t}-B_{e,t})\right],\\
\mu_{\theta_\delta^U}-\theta_\delta^U
&=\sum_{t=0}^1\left[-T_\delta(\widetilde v_t,v_t)
+\sigma_\delta(\widetilde v_t)B_{0,t}
+\{1-\sigma_\delta(\widetilde v_t)\}B_{1,t}\right].
\end{aligned}
\label{eq:s2_lower_conditional_mean}
\end{equation}
Thus each conditional-mean bias contains a scalar Taylor remainder and weighted component biases.

The derivatives of the smoothing function satisfy
\[
s_\delta'=\sigma_\delta\in[0,1],
\qquad s_\delta''=\frac{\sigma_\delta(1-\sigma_\delta)}{\delta}\le\frac1{4\delta}.
\]
Taylor's theorem with the second-derivative bound gives the quadratic inequality below. The mean value theorem and $|s_\delta'|\le1$ give the linear inequality,
\begin{equation}
|T_\delta(a,b)|\le\frac{(a-b)^2}{8\delta},
\qquad
|T_\delta(a,b)|\le|s_\delta(a)-s_\delta(b)|+|s_\delta'(a)(a-b)|\le2|a-b|.
\label{eq:s2_taylor_remainder_bound}
\end{equation}

To relate these bounds to $\varepsilon_n$, first account for the component clipping. For $0\le r\le e_t$,
\[
|\min\{\max(x,0),\widetilde e_t\}-r|
\le|x-r|+|\widetilde e_t-e_t|.
\]
This follows by projecting onto $[0,e_t]$ and then moving its upper endpoint. The component identity \eqref{eq:rho_identity}, the definition of $\varepsilon_n$, and H\"older's inequality therefore give
\[
\max\{\|\widetilde u_t-u_t\|_4,\|\widetilde v_t-v_t\|_4\}\le C\varepsilon_n,
\qquad
\max\{\|B_{0,t}\|_2,\|B_{1,t}\|_2,\|B_{e,t}\|_2\}\le C\varepsilon_n^2.
\]
Taking $L_2$ norms in \eqref{eq:s2_taylor_remainder_bound} gives
\[
\|T_\delta(\widetilde u_t,u_t)\|_2
\le C\min\{\delta^{-1}\|\widetilde u_t-u_t\|_4^2,\|\widetilde u_t-u_t\|_2\}
\le C\min\{\delta^{-1}\varepsilon_n^2,\varepsilon_n\},
\]
and the same bound holds for $\widetilde v_t,v_t$. The weighted component biases have $L_2$ norm at most $C\varepsilon_n^2$ because $0\le\sigma_\delta\le1$. Assumption~\ref{ass:first_stage_error} gives $\varepsilon_n\le1$. For the smoothing range $0<\delta\le1$ in Theorem~\ref{thm:s2_error},
\[
\varepsilon_n^2\le\min\{\delta^{-1}\varepsilon_n^2,\varepsilon_n\}.
\]
Combining the two contributions in \eqref{eq:s2_lower_conditional_mean} and squaring yields, for every fold,
\begin{equation}
\|\mu_g-g\|_2^2
\le C\min\{\delta^{-2}\varepsilon_n^4,\varepsilon_n^2\},
\qquad g\in\{\theta_\delta^L,\theta_\delta^U\}.
\label{eq:s2_mean_bias}
\end{equation}

\subsection{Proof of Theorem~\ref{thm:s2_error}}
\label{app:s2_error_proof}

On the simultaneous event from Appendix~\ref{app:oracle_learning}, apply \eqref{eq:oracle_regression_bound} to $g=\theta_\delta^j$ and use \eqref{eq:s2_mean_bias}. For every fold $k$ and $j\in\{L,U\}$,
\begin{equation}
\|\widehat\theta_\delta^{j,k,\mathrm{raw}}-\theta_\delta^j\|_2^2
\le C_j\left\{b_{n,j}^2+\frac{r_{n,j}^2}{M^2}+\frac{\log(R/\alpha)}{n}
+\min\{\delta^{-2}\varepsilon_n^4,\varepsilon_n^2\}\right\}.
\label{eq:s2_lower_error}
\end{equation}
The smoothing bound gives $\|\theta_\delta^j-\theta^j\|_\infty\le2\delta\log 2$. Clipping to $[0,1]$ cannot increase distance from $\theta^j(w)\in[0,1]$, so
\[
\|P_{[0,1]}(\widehat\theta_\delta^{j,k,\mathrm{raw}})-\theta^j\|_2^2
\le2\|\widehat\theta_\delta^{j,k,\mathrm{raw}}-\theta_\delta^j\|_2^2
+8\delta^2\log^2 2.
\]
Insert \eqref{eq:s2_lower_error} and apply Jensen's inequality to the average of the clipped fold predictions. This proves \eqref{eq:s2_sharp_lower_error}--\eqref{eq:s2_sharp_upper_error} on an event of probability at least $1-\alpha$. The constants are uniform over $0<\delta\le1$.

\section{Additional Simulation Results}
\label{app:additional_sim_figs}

This appendix collects supplementary simulation results referenced in the main text.

\begin{figure}[H]
\centering
\includegraphics[width=0.92\textwidth]{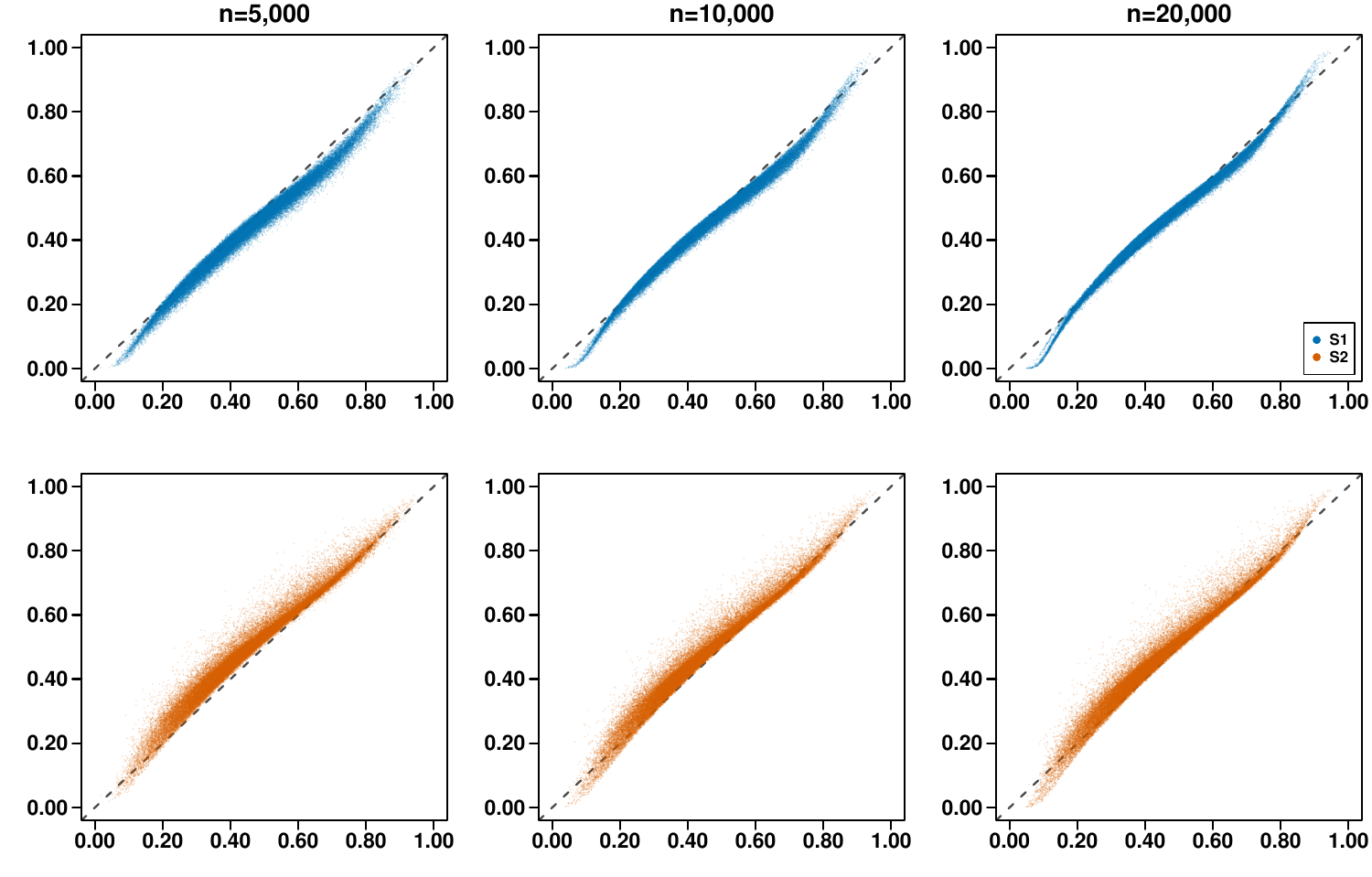}
\caption{Monte Carlo mean estimates versus true upper bounds across sample sizes at $\delta=0.01$. The horizontal axis is the true conditional upper bound and the vertical axis is the corresponding Monte Carlo mean estimated upper bound. Each point represents one of a fixed subsample of $50{,}000$ evaluation points, with estimates averaged over 100 Monte Carlo replicates. Columns correspond to $n=5000$, $10000$, and $20000$. The rows show Strategy~1 and Strategy~2. The dashed diagonal denotes equality between the estimate and the truth.}
\label{fig:scatter_upper_by_n}
\end{figure}

\begin{figure}[H]
\centering
\includegraphics[width=0.98\textwidth]{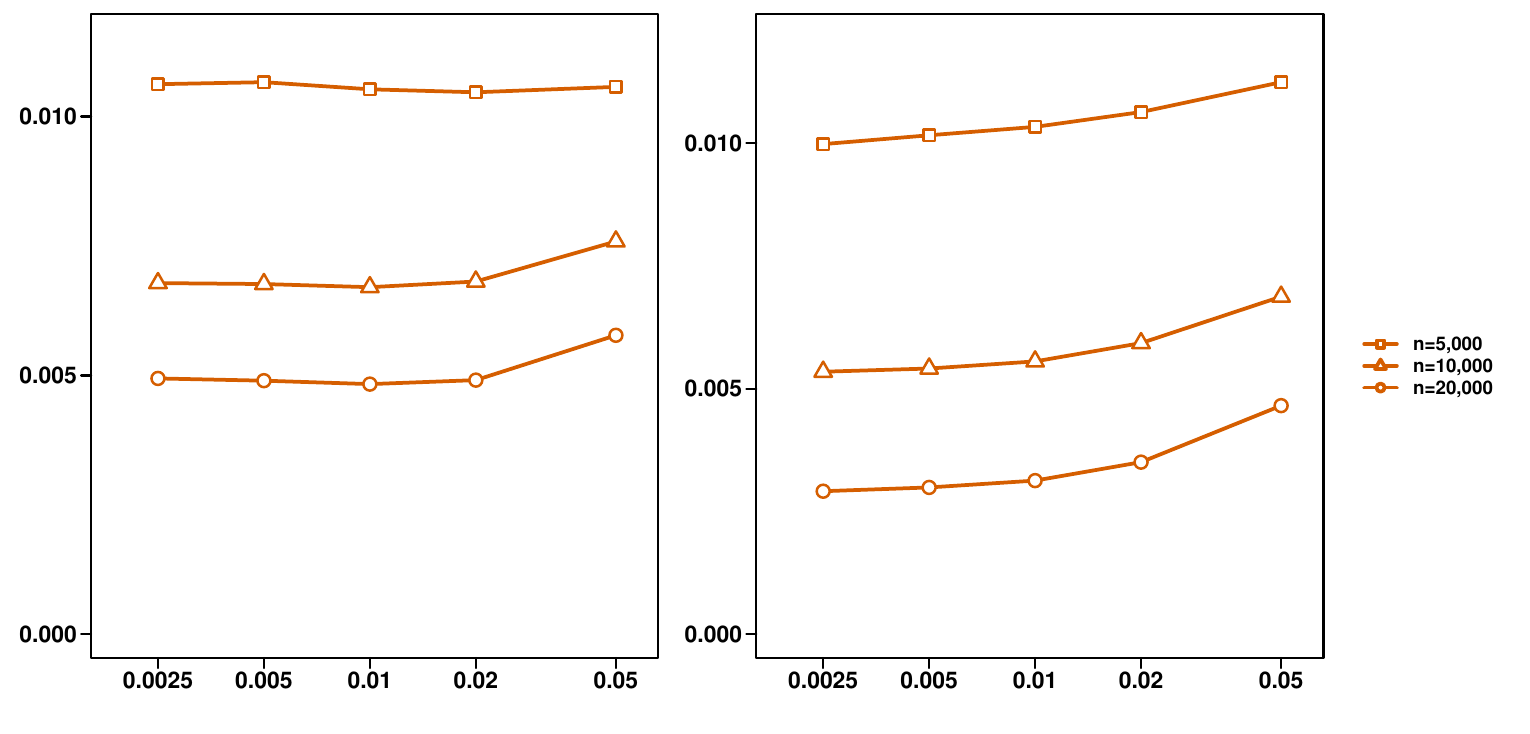}
\caption{Strategy~2 smoothing-parameter sensitivity. The horizontal axis is $\delta$ on a logarithmic scale and the vertical axis is integrated MSE on its original scale. The left and right panels show lower and upper bounds, respectively. Point shapes identify sample size. Each point uses $100$ replicates under the primary simulation DGP, evaluated against the true fused bounds on the same $10^6$ evaluation points.}
\label{fig:delta_sensitivity}
\end{figure}

\subsection{Per-sample-size results}
\newcommand{\AppendixSettingFigures}[1]{
\begin{figure}[H]
\centering
\includegraphics[width=0.72\textwidth]{\simplotdir/N#1_delta0.01/metrics_comparison.pdf}
\caption{Integrated error summary at $n=#1$ and $\delta=0.01$. The horizontal axis identifies the estimator and endpoint. Bars show integrated squared bias, variance, and MSE on the original probability scale.}
\end{figure}
}
\AppendixSettingFigures{5000}
\AppendixSettingFigures{10000}
\AppendixSettingFigures{20000}

\end{document}